\ifdefined\XeTeXrevision\else
\pdfoutput=1
\fi
\documentclass[sigplan,10pt,nonacm]{acmart}
\renewcommand\footnotetextcopyrightpermission[1]{}
\acmConference[Preprint]{arXiv}{2026}{}
\acmBooktitle{}

\newcommand{\MiniMeshRepoUrl}{https://github.com/YinChingZ/MiniMesh}
\newcommand{\MiniMeshZenodoDoi}{10.5281/zenodo.24770264}
\newcommand{\MiniMeshZenodoUrl}{https://doi.org/10.5281/zenodo.24770264}
\newcommand{\MiniMeshIntroArtifactFootnote}{\footnote{Public runtime source code (\mbox{Apache-2.0}): \url{\MiniMeshRepoUrl}; frozen \ManifestFilesVerified-file SHA-256-verified experimental artifacts (\mbox{CC-BY-4.0}): \url{\MiniMeshZenodoUrl}.}}
\newcommand{\MiniMeshArtifactStatement}{%
  All \sys runtime source code, cluster benchmark harnesses, test suites, and figure/macro reproduction scripts are publicly available under Apache-2.0 at \url{\MiniMeshRepoUrl}, and the complete \ManifestFilesVerified-file SHA-256-verified experimental artifact archive (raw/processed JSON bundles, \texttt{macmon} telemetry, and aligned Perfetto traces, verified locally via \texttt{verify\_sha256.py}) is permanently archived on Zenodo at DOI~\href{\MiniMeshZenodoUrl}{\texttt{\MiniMeshZenodoDoi}}.%
}

\usepackage{booktabs}
\usepackage{graphicx}
\usepackage{xcolor}
\usepackage{amsmath}
\usepackage{xspace}
\usepackage{microtype}
\usepackage{multirow}
\usepackage{algorithm}
\usepackage{algpseudocode}

\graphicspath{{figures/}{../figures/}}

\newcommand{\ClusterMeshProbes}{49}
\newcommand{\ClusterNodes}{7}
\newcommand{\ClusterRamGiB}{112}
\newcommand{\CtqDivergedPrompts}{19}
\newcommand{\CtqExactPos}{4,118}
\newcommand{\CtqExactPrompts}{21}
\newcommand{\CtqGsmCapNoEos}{10}
\newcommand{\CtqGsmPassPp}{1}
\newcommand{\CtqGsmUnresolved}{9}
\newcommand{\CtqHeAgree}{10}
\newcommand{\CtqHeExactTok}{7}
\newcommand{\CtqHeFailFunc}{2}
\newcommand{\CtqHeFailSyn}{1}
\newcommand{\CtqHePassPp}{7}

\newcommand{\CtqPpMarginIqr}{0.125}
\newcommand{\CtqPpMarginMax}{0.438}
\newcommand{\CtqPpMarginMed}{0.125}
\newcommand{\CtqTotalPos}{5,120}
\newcommand{\CtqTotalPrompts}{40}
\newcommand{\CtqTpMarginIqr}{0.125}
\newcommand{\CtqTpMarginMax}{0.750}
\newcommand{\CtqTpMarginMed}{0.062}
\newcommand{\DenseNumLayers}{64}
\newcommand{\DenseVocabSize}{248,320}
\newcommand{\DraftSmallAcceptPct}{44.94}
\newcommand{\DraftSmallEmitPerRound}{2.74}
\newcommand{\DraftSmallMsMax}{10.02}
\newcommand{\DraftSmallMsMin}{9.86}
\newcommand{\DraftSmallRssGiB}{0.74}
\newcommand{\DraftSmallTpsMax}{9.38}
\newcommand{\DraftSmallTpsMin}{8.94}
\newcommand{\DraftXmidMiniOneAvailGiB}{7.98}
\newcommand{\DraftXmidReqKFourGiB}{10.55}
\newcommand{\DraftXmidReqKThreeGiB}{10.45}
\newcommand{\DraftXmidSafeBudgetGiB}{6.78}
\newcommand{\DraftXmidSafeRatioPct}{85}
\newcommand{\DraftXmidWeightGiB}{8.86}
\newcommand{\DraftXmidWiredLimitGiB}{12.50}
\newcommand{\DvfsFreqIntervalMinThreeMs}{99.96}
\newcommand{\DvfsFreqIntervalMinTwoMs}{100.02}
\newcommand{\DvfsFreqTFiveOffRMinThree}{0.560}
\newcommand{\DvfsFreqTFiveOffRMinTwo}{0.588}
\newcommand{\DvfsFreqTFiveSevenOffMHz}{804}
\newcommand{\DvfsFreqTFiveSixOffMHz}{867}
\newcommand{\DvfsFreqTFiveZeroMHz}{1,568}
\newcommand{\DvfsFreqTOneOffRMinThree}{0.925}
\newcommand{\DvfsFreqTOneOffRMinTwo}{0.982}
\newcommand{\DvfsFreqTOneSevenOffMHz}{799}
\newcommand{\DvfsFreqTOneSevenOffMs}{142.60}
\newcommand{\DvfsFreqTOneSevenWarmMs}{66.94}
\newcommand{\DvfsFreqTOneWarmRMinThree}{0.074}
\newcommand{\DvfsFreqTOneWarmRMinTwo}{0.032}
\newcommand{\DvfsFreqTOneZeroMHz}{1,577}
\newcommand{\DvfsFreqTOneZeroMs}{66.55}
\newcommand{\DvfsOnsetTFiveMs}{6}
\newcommand{\DvfsOnsetTOneMs}{7}

\newcommand{\DvfsStageTwoGapMs}{850}
\newcommand{\DvfsTFiveEightFiftyOffMs}{389.9}
\newcommand{\DvfsTFiveEightFiftyOffPowerW}{0.28}
\newcommand{\DvfsTFiveEightFiftyOnMs}{73.0}

\newcommand{\DvfsTFiveFiftyOffPowerW}{0.91}
\newcommand{\DvfsTFiveFiveHundredOffMs}{192.8}
\newcommand{\DvfsTFiveStageOneRatio}{2.67}
\newcommand{\DvfsTFiveStageTwoRatio}{5.39}
\newcommand{\DvfsTFiveZeroOffMs}{72.3}

\newcommand{\DvfsTFiveZeroPowerW}{12.05}

\newcommand{\DvfsTOneEightFiftyOnMs}{67.7}
\newcommand{\DvfsTOneHundredOffMs}{150.1}
\newcommand{\DvfsTOnePeakRatio}{2.32}
\newcommand{\DvfsTOneStageOneRatio}{2.26}
\newcommand{\DvfsTOneThreeHundredOffMs}{154.5}
\newcommand{\DvfsTOneZeroOffMs}{66.5}

\newcommand{\DvfsTOneZeroPowerW}{6.53}
\newcommand{\DvfsZeroFreqMHz}{1576}
\newcommand{\EnDecOnlyFirstWarmMaxMs}{86.6}
\newcommand{\EnDecOnlyFirstWarmMinMs}{5.3}

\newcommand{\EnKFourAllTtftMs}{4,620}

\newcommand{\FastStageComputeMaxMs}{80}
\newcommand{\FastStageComputeMinMs}{57}

\newcommand{\GigEBwFiveTwelveMbps}{915}

\newcommand{\GigECtrlRttMed}{0.72}

\newcommand{\GitCommitShort}{812c646}
\newcommand{\GitTag}{v1.2-paper-freeze}
\newcommand{\HtenMoeAdapSpeedupPp}{1.32}
\newcommand{\HtenMoeAdapTps}{20.16}

\newcommand{\HtenMoeAdapTpsSdThree}{0.268}
\newcommand{\HtenMoeAdapTpsThree}{20.156}
\newcommand{\HtenMoeAdapTtft}{641}
\newcommand{\HtenMoeAdapTtftSd}{8}
\newcommand{\HtenMoeKThreeSpeedupEp}{13.96}
\newcommand{\HtenMoeKThreeSpeedupPp}{1.55}
\newcommand{\HtenMoeKThreeTps}{23.63}

\newcommand{\HtenMoeKThreeTpsCiHiThree}{23.806}

\newcommand{\HtenMoeKThreeTpsCiLoThree}{23.458}

\newcommand{\HtenMoeKThreeTpsSd}{0.24}
\newcommand{\HtenMoeKThreeTpsSdThree}{0.243}
\newcommand{\HtenMoeKThreeTpsThree}{23.632}
\newcommand{\HtenMoeKThreeTtft}{645}
\newcommand{\HtenMoeKThreeTtftSd}{8}

\newcommand{\HtenMoePpTpsCiHiThree}{15.353}

\newcommand{\HtenMoePpTpsCiLoThree}{15.182}

\newcommand{\HtenMoePpTpsSdThree}{0.119}
\newcommand{\HtenMoePpTpsThree}{15.268}
\newcommand{\HtenMoePpTtft}{604}
\newcommand{\HtenMoePpTtftSd}{8}
\newcommand{\HtenQEightKFiveDecClusterW}{54.64}

\newcommand{\HtenQEightKFiveDecJTok}{5.89}

\newcommand{\HtenQEightKFiveDecTps}{9.28}

\newcommand{\HtenQEightKFiveDecTpsSdThree}{0.051}
\newcommand{\HtenQEightKFiveDecTpsThree}{9.284}

\newcommand{\HtenQEightKFourDecClusterW}{52.01}

\newcommand{\HtenQEightKFourDecJTok}{5.56}

\newcommand{\HtenQEightKFourDecJTokThree}{5.561}
\newcommand{\HtenQEightKFourDecNodeW}{7.43}
\newcommand{\HtenQEightKFourDecTps}{9.35}

\newcommand{\HtenQEightKFourDecTpsCiHiThree}{9.432}

\newcommand{\HtenQEightKFourDecTpsCiLoThree}{9.273}

\newcommand{\HtenQEightKFourDecTpsSd}{0.11}
\newcommand{\HtenQEightKFourDecTpsSdThree}{0.111}
\newcommand{\HtenQEightKFourDecTpsThree}{9.352}
\newcommand{\HtenQEightKFourDecTtft}{4,586}
\newcommand{\HtenQEightKFourDecTtftSd}{209}
\newcommand{\HtenQEightKFourKwRescue}{2.49}
\newcommand{\HtenQEightKFourOffClusterW}{2.13}

\newcommand{\HtenQEightKFourOffJTok}{0.58}

\newcommand{\HtenQEightKFourOffJTokThree}{0.579}

\newcommand{\HtenQEightKFourOffTps}{3.76}

\newcommand{\HtenQEightKFourOffTpsCiHiThree}{4.224}

\newcommand{\HtenQEightKFourOffTpsCiLoThree}{3.293}
\newcommand{\HtenQEightKFourOffTpsMax}{4.08}
\newcommand{\HtenQEightKFourOffTpsMin}{1.95}
\newcommand{\HtenQEightKFourOffTpsSd}{0.65}
\newcommand{\HtenQEightKFourOffTpsSdThree}{0.651}
\newcommand{\HtenQEightKFourOffTpsThree}{3.758}
\newcommand{\HtenQEightKFourOffTtft}{3,427}
\newcommand{\HtenQEightKFourOffTtftSd}{95}
\newcommand{\HtenQEightKFourOffVsPp}{1.20}
\newcommand{\HtenQEightKFourSdCollapse}{5.85}
\newcommand{\HtenQEightPpTps}{3.14}

\newcommand{\HtenQEightPpTpsCiHiThree}{3.140}

\newcommand{\HtenQEightPpTpsCiLoThree}{3.134}

\newcommand{\HtenQEightPpTpsSdThree}{0.005}
\newcommand{\HtenQEightPpTpsThree}{3.137}
\newcommand{\HtenQEightPpTtft}{2,651}
\newcommand{\HtenQEightPpTtftSd}{7}
\newcommand{\HtenQEightSpecEnergySavingsPct}{41.6}
\newcommand{\HtenQEightSpeedupPp}{2.98}
\newcommand{\HtenQEightSpeedupStockTb}{2.64}
\newcommand{\HtenQEightTpDecClusterW}{42.97}

\newcommand{\HtenQEightTpDecJTok}{9.53}

\newcommand{\HtenQEightTpDecJTokThree}{9.525}

\newcommand{\HtenQEightTpDecTps}{4.51}

\newcommand{\HtenQEightTpDecTpsCiHiThree}{4.521}

\newcommand{\HtenQEightTpDecTpsCiLoThree}{4.502}

\newcommand{\HtenQEightTpDecTpsSdThree}{0.013}
\newcommand{\HtenQEightTpDecTpsThree}{4.511}
\newcommand{\HtenQEightTpDecTtft}{4,443}
\newcommand{\HtenQEightTpDecTtftSd}{169}
\newcommand{\HtenQEightTpDecVsPp}{1.44}
\newcommand{\HtenQEightTpKwRescue}{2.22}
\newcommand{\HtenQEightTpOffClusterW}{1.93}

\newcommand{\HtenQEightTpOffJTok}{0.95}

\newcommand{\HtenQEightTpOffJTokThree}{0.949}

\newcommand{\HtenQEightTpOffTps}{2.03}

\newcommand{\HtenQEightTpOffTpsCiHiThree}{2.041}

\newcommand{\HtenQEightTpOffTpsCiLoThree}{2.016}

\newcommand{\HtenQEightTpOffTpsSd}{0.02}
\newcommand{\HtenQEightTpOffTpsSdThree}{0.018}
\newcommand{\HtenQEightTpOffTpsThree}{2.029}
\newcommand{\HtenQEightTpOffTtft}{4,441}
\newcommand{\HtenQEightTpOffTtftSd}{557}
\newcommand{\HtenQEightTpOffVsPp}{0.65}
\newcommand{\HtenQFourAdaptiveSpeedupStock}{1.12}
\newcommand{\LcEightyExactRuns}{80}

\newcommand{\LcEightyMoeSixteenKMbDropPct}{28.1}
\newcommand{\LcEightyMoeSixteenKMbOneTwentyEightCiHi}{1.003}
\newcommand{\LcEightyMoeSixteenKMbOneTwentyEightCiLo}{1.001}
\newcommand{\LcEightyMoeSixteenKMbOneTwentyEightGigEPreTps}{1439.4}
\newcommand{\LcEightyMoeSixteenKMbOneTwentyEightGigES}{11.39}
\newcommand{\LcEightyMoeSixteenKMbOneTwentyEightRatio}{1.002}
\newcommand{\LcEightyMoeSixteenKMbOneTwentyEightTbPreTps}{1436.9}
\newcommand{\LcEightyMoeSixteenKMbOneTwentyEightTbS}{11.41}
\newcommand{\LcEightyMoeSixteenKMbThirtyTwoCiHi}{0.993}
\newcommand{\LcEightyMoeSixteenKMbThirtyTwoCiLo}{0.987}

\newcommand{\LcEightyMoeSixteenKMbThirtyTwoGigES}{16.03}
\newcommand{\LcEightyMoeSixteenKMbThirtyTwoRatio}{0.990}

\newcommand{\LcEightyMoeSixteenKMbThirtyTwoTbS}{15.87}

\newcommand{\LcEightyQEightSixteenKMbOneTwentyEightCiHi}{1.004}
\newcommand{\LcEightyQEightSixteenKMbOneTwentyEightCiLo}{0.990}

\newcommand{\LcEightyQEightSixteenKMbOneTwentyEightGigES}{68.93}
\newcommand{\LcEightyQEightSixteenKMbOneTwentyEightRatio}{0.997}

\newcommand{\LcEightyQEightSixteenKMbOneTwentyEightTbS}{68.74}
\newcommand{\LcEightyQEightSixteenKMbThirtyTwoCiHi}{1.003}
\newcommand{\LcEightyQEightSixteenKMbThirtyTwoCiLo}{0.998}

\newcommand{\LcEightyQEightSixteenKMbThirtyTwoGigES}{71.42}
\newcommand{\LcEightyQEightSixteenKMbThirtyTwoRatio}{1.001}

\newcommand{\LcEightyQEightSixteenKMbThirtyTwoTbS}{71.47}

\newcommand{\LcEightyTotalRuns}{80}
\newcommand{\LcEightyTwoToEightKRatioMax}{1.010}
\newcommand{\LcEightyTwoToEightKRatioMin}{0.985}
\newcommand{\LcMaxTokens}{16,384}

\newcommand{\LogitProbeExact}{80}
\newcommand{\LogitProbePairs}{80}
\newcommand{\ManifestFilesVerified}{285}
\newcommand{\MinimeshPeakSwapMiB}{455}

\newcommand{\MlxLmVersion}{0.32.0}
\newcommand{\MlxVersion}{0.32.2}
\newcommand{\MoeActivationKiB}{4.00}
\newcommand{\MoeCheckpointGiB}{19.03}
\newcommand{\MoeCodeDecOnPrefTopSixteenPct}{32.6}

\newcommand{\MoeCodePrefillGini}{0.801}
\newcommand{\MoeCodePrefillTopSixteenPct}{51.2}

\newcommand{\MoeEpActiveRemotePeers}{4.29}
\newcommand{\MoeEpControlPct}{1.3}
\newcommand{\MoeEpDedupFloorKiB}{1371.7}
\newcommand{\MoeEpDedupFloorRatio}{56.7}
\newcommand{\MoeEpDispOnlyDedupRatio}{73.7}
\newcommand{\MoeEpGigESevenDecTps}{6.48}
\newcommand{\MoeEpGigESevenPreTps}{52.00}
\newcommand{\MoeEpGigEShadowDecRatio}{0.73}
\newcommand{\MoeEpGigEShadowPreRatio}{1.55}
\newcommand{\MoeEpGigEShadowSevenDecTps}{4.74}
\newcommand{\MoeEpGigEShadowSevenPreTps}{80.82}
\newcommand{\MoeEpHybOneDecTps}{1.65}
\newcommand{\MoeEpHybOnePreTps}{42.94}
\newcommand{\MoeEpHybSevenDecTps}{5.38}
\newcommand{\MoeEpHybSevenPreTps}{86.94}
\newcommand{\MoeEpHybShadowDecRatio}{0.92}
\newcommand{\MoeEpHybShadowOneDecTps}{2.07}
\newcommand{\MoeEpHybShadowOnePreTps}{43.65}
\newcommand{\MoeEpHybShadowPreRatio}{1.65}
\newcommand{\MoeEpHybShadowSevenDecTps}{4.94}
\newcommand{\MoeEpHybShadowSevenPreTps}{143.20}
\newcommand{\MoeEpIdealPayloadKiB}{2194.3}
\newcommand{\MoeEpPayloadPct}{98.7}
\newcommand{\MoeEpShadowDecodeKiBPerTok}{2071.8}
\newcommand{\MoeEpShadowPrefillTps}{29.41}
\newcommand{\MoeEpShadowTps}{1.58}
\newcommand{\MoeEpSingleShadowDecodeRatio}{0.93}

\newcommand{\MoeEpSingleShadowWireDropPct}{6.8}
\newcommand{\MoeEpTbOneDecTps}{1.60}
\newcommand{\MoeEpTbOnePreTps}{22.49}
\newcommand{\MoeEpTbSevenDecTps}{4.89}
\newcommand{\MoeEpTbSevenPreTps}{162.85}
\newcommand{\MoeEpTbSevenVsGigERatio}{3.13}
\newcommand{\MoeEpUniformDecodeKiBPerTok}{2222.2}
\newcommand{\MoeEpUniformPrefillTps}{32.43}
\newcommand{\MoeEpUniformTps}{1.69}
\newcommand{\MoeEpVsPpSeven}{0.11}
\newcommand{\MoeHiddenSize}{2,048}

\newcommand{\MoeMathDecodeTopSixteenPct}{45.4}

\newcommand{\MoeNumExperts}{256}
\newcommand{\MoeNumLayers}{40}
\newcommand{\MoeOrigDecOnPrefTopSixteenPct}{24.6}
\newcommand{\MoeOrigDecodeGini}{0.769}

\newcommand{\MoeOrigPrefillGini}{0.753}
\newcommand{\MoeOrigPrefillTopSixteenPct}{43.2}

\newcommand{\MoePooledDecOnPrefTopSixteenPct}{22.9}

\newcommand{\MoePpControlKiB}{0.20}
\newcommand{\MoePpDecodeKiBPerTok}{24.20}
\newcommand{\MoePpIdealPayloadKiB}{24.00}

\newcommand{\MoePpPayloadPct}{99.2}

\newcommand{\MoeProseDecodeGini}{0.729}
\newcommand{\MoeProseDecodeTopSixteenPct}{40.4}

\newcommand{\MoeShadowExtraGiB}{0.527}

\newcommand{\MoeStockMinReqGiB}{9.00}
\newcommand{\MoeStockMiniSixFloorGiB}{10.0}
\newcommand{\MoeStockMiniSixFreeGiB}{15.04}
\newcommand{\MoeStockMiniSixUsableGiB}{5.04}
\newcommand{\MoeWireRatioEpOverPp}{91.8}

\newcommand{\MpSpecTargetExactRuns}{16}
\newcommand{\MpSpecTotalRuns}{16}
\newcommand{\NodeRamGiB}{16}
\newcommand{\OptOneAmortizationFactor}{2.70}
\newcommand{\OptOneCommitMaxMs}{0.64}
\newcommand{\OptOneCommitMinMs}{0.15}

\newcommand{\OptOneStageFiveTokMs}{77.12}
\newcommand{\OptOneStageOneTokMs}{41.65}
\newcommand{\OsVersion}{15.3.1}
\newcommand{\PairTFiveArMs}{9.59}
\newcommand{\PairTFiveArPerCallUs}{218.0}
\newcommand{\PairTFiveComputeMs}{63.13}
\newcommand{\PairTFiveTotalMs}{72.72}
\newcommand{\PairTOneArMs}{7.86}
\newcommand{\PairTOneArPerCallUs}{178.6}
\newcommand{\PairTOneComputeMs}{58.83}
\newcommand{\PairTOneTotalMs}{66.68}
\newcommand{\PromptCodeTokens}{453}
\newcommand{\PromptMathTokens}{456}
\newcommand{\PromptOrigTokens}{509}
\newcommand{\PromptProseTokens}{470}
\newcommand{\PubFortyMoeAllAdapAcceptMean}{70.9}
\newcommand{\PubFortyMoeAllAdapMean}{22.31}
\newcommand{\PubFortyMoeAllAdapSd}{5.66}
\newcommand{\PubFortyMoeAllAdapSpeedPp}{1.39}
\newcommand{\PubFortyMoeAllKThreeAcceptMean}{64.6}
\newcommand{\PubFortyMoeAllKThreeMean}{21.95}
\newcommand{\PubFortyMoeAllKThreeSd}{5.14}
\newcommand{\PubFortyMoeAllKThreeSpeedPp}{1.37}
\newcommand{\PubFortyMoeAllPpMean}{15.12}
\newcommand{\PubFortyMoeAllPpSd}{0.11}

\newcommand{\PubFortyMoeAllProfileMean}{8.10}
\newcommand{\PubFortyMoeAllProfileSd}{0.11}

\newcommand{\PubFortyMoeCnnAdapAcceptMean}{51.5}
\newcommand{\PubFortyMoeCnnAdapMean}{16.41}
\newcommand{\PubFortyMoeCnnAdapSd}{1.51}
\newcommand{\PubFortyMoeCnnAdapSpeedPp}{1.08}
\newcommand{\PubFortyMoeCnnKThreeAcceptMean}{45.4}
\newcommand{\PubFortyMoeCnnKThreeMean}{16.40}
\newcommand{\PubFortyMoeCnnKThreeSd}{1.74}

\newcommand{\PubFortyMoeCnnPpMean}{15.07}
\newcommand{\PubFortyMoeCnnPpSd}{0.14}

\newcommand{\PubFortyMoeGsmAdapAcceptMean}{81.1}
\newcommand{\PubFortyMoeGsmAdapMean}{25.10}
\newcommand{\PubFortyMoeGsmAdapSd}{1.96}
\newcommand{\PubFortyMoeGsmAdapSpeedPp}{1.65}
\newcommand{\PubFortyMoeGsmKThreeAcceptMean}{75.2}
\newcommand{\PubFortyMoeGsmKThreeMean}{24.89}
\newcommand{\PubFortyMoeGsmKThreeSd}{1.90}

\newcommand{\PubFortyMoeGsmPpMean}{15.12}
\newcommand{\PubFortyMoeGsmPpSd}{0.07}

\newcommand{\PubFortyMoeHeAdapAcceptMean}{85.0}
\newcommand{\PubFortyMoeHeAdapMean}{27.30}
\newcommand{\PubFortyMoeHeAdapSd}{6.31}
\newcommand{\PubFortyMoeHeAdapSpeedPp}{1.71}
\newcommand{\PubFortyMoeHeKThreeAcceptMean}{78.1}
\newcommand{\PubFortyMoeHeKThreeMean}{26.16}
\newcommand{\PubFortyMoeHeKThreeSd}{5.38}

\newcommand{\PubFortyMoeHePpMean}{15.19}
\newcommand{\PubFortyMoeHePpSd}{0.09}

\newcommand{\PubFortyMoeMtAdapAcceptMean}{66.0}
\newcommand{\PubFortyMoeMtAdapMean}{20.42}
\newcommand{\PubFortyMoeMtAdapSd}{3.72}
\newcommand{\PubFortyMoeMtAdapSpeedPp}{1.31}
\newcommand{\PubFortyMoeMtKThreeAcceptMean}{59.6}
\newcommand{\PubFortyMoeMtKThreeMean}{20.33}
\newcommand{\PubFortyMoeMtKThreeSd}{3.53}

\newcommand{\PubFortyMoeMtPpMean}{15.12}
\newcommand{\PubFortyMoeMtPpSd}{0.11}

\newcommand{\PubFortyMoePerPromptCnnDecOnPref}{31.6}
\newcommand{\PubFortyMoePerPromptDecGiniMean}{0.740}
\newcommand{\PubFortyMoePerPromptDecGiniSd}{0.025}
\newcommand{\PubFortyMoePerPromptDecOnPrefMean}{28.6}
\newcommand{\PubFortyMoePerPromptDecOnPrefSd}{4.5}
\newcommand{\PubFortyMoePerPromptDecOnPrefSdTwo}{4.53}
\newcommand{\PubFortyMoePerPromptDecOnPrefTwo}{28.61}
\newcommand{\PubFortyMoePerPromptDecTopSixteenMean}{43.8}

\newcommand{\PubFortyMoePerPromptMtDecOnPref}{26.4}
\newcommand{\PubFortyMoePerPromptPrefGiniMean}{0.795}
\newcommand{\PubFortyMoePerPromptPrefGiniSd}{0.051}
\newcommand{\PubFortyMoePerPromptPrefTopSixteenMean}{52.8}

\newcommand{\PubFortyMoePoolDecGini}{0.433}
\newcommand{\PubFortyMoePoolDecOnPref}{12.5}
\newcommand{\PubFortyMoePoolDecOnPrefTwo}{12.48}
\newcommand{\PubFortyMoePoolDecTopSixteen}{21.7}
\newcommand{\PubFortyMoePoolPrefGini}{0.569}
\newcommand{\PubFortyMoePoolPrefTopSixteen}{29.4}
\newcommand{\PubFortyMoeProfDecTimePct}{86.8}
\newcommand{\PubFortyMoeProfLossPct}{46.5}
\newcommand{\PubFortyMoeProfTtftPct}{26.5}
\newcommand{\PubFortyQEightAllKFiveAcceptMean}{49.0}
\newcommand{\PubFortyQEightAllKFiveMean}{11.61}
\newcommand{\PubFortyQEightAllKFiveSd}{3.41}
\newcommand{\PubFortyQEightAllKFiveSpeedPp}{3.38}
\newcommand{\PubFortyQEightAllKFiveSpeedTgt}{2.32}
\newcommand{\PubFortyQEightAllKFourAcceptMean}{53.7}
\newcommand{\PubFortyQEightAllKFourMean}{11.24}
\newcommand{\PubFortyQEightAllKFourSd}{2.84}
\newcommand{\PubFortyQEightAllKFourSpeedPp}{3.35}
\newcommand{\PubFortyQEightAllKFourSpeedTgt}{2.30}
\newcommand{\PubFortyQEightAllPpMean}{3.15}
\newcommand{\PubFortyQEightAllPpSd}{0.01}

\newcommand{\PubFortyQEightAllTpMean}{4.59}
\newcommand{\PubFortyQEightAllTpSd}{0.02}
\newcommand{\PubFortyQEightAllTpSpeedPp}{1.46}

\newcommand{\PubFortyQEightCnnKFiveMean}{8.15}
\newcommand{\PubFortyQEightCnnKFiveSd}{0.97}
\newcommand{\PubFortyQEightCnnKFiveSpeedPp}{2.56}

\newcommand{\PubFortyQEightCnnKFourMean}{8.36}
\newcommand{\PubFortyQEightCnnKFourSd}{0.93}
\newcommand{\PubFortyQEightCnnKFourSpeedPp}{2.63}

\newcommand{\PubFortyQEightCnnPpMean}{3.14}
\newcommand{\PubFortyQEightCnnPpSd}{0.01}

\newcommand{\PubFortyQEightCnnTpMean}{4.57}
\newcommand{\PubFortyQEightCnnTpSd}{0.01}

\newcommand{\PubFortyQEightGsmKFiveMean}{14.15}
\newcommand{\PubFortyQEightGsmKFiveSd}{1.63}
\newcommand{\PubFortyQEightGsmKFiveSpeedPp}{4.43}
\newcommand{\PubFortyQEightGsmKFiveSpeedTgt}{3.04}

\newcommand{\PubFortyQEightGsmKFourMean}{13.52}
\newcommand{\PubFortyQEightGsmKFourSd}{1.31}

\newcommand{\PubFortyQEightGsmPpMean}{3.15}
\newcommand{\PubFortyQEightGsmPpSd}{0.00}

\newcommand{\PubFortyQEightGsmTpMean}{4.59}
\newcommand{\PubFortyQEightGsmTpSd}{0.02}

\newcommand{\PubFortyQEightHeKFiveMean}{13.01}
\newcommand{\PubFortyQEightHeKFiveSd}{4.17}
\newcommand{\PubFortyQEightHeKFiveSpeedPp}{3.70}

\newcommand{\PubFortyQEightHeKFourMean}{12.28}
\newcommand{\PubFortyQEightHeKFourSd}{3.34}

\newcommand{\PubFortyQEightHePpMean}{3.15}
\newcommand{\PubFortyQEightHePpSd}{0.01}

\newcommand{\PubFortyQEightHeTpMean}{4.59}
\newcommand{\PubFortyQEightHeTpSd}{0.02}

\newcommand{\PubFortyQEightMtKFiveMean}{11.12}
\newcommand{\PubFortyQEightMtKFiveSd}{2.57}
\newcommand{\PubFortyQEightMtKFiveSpeedPp}{3.37}

\newcommand{\PubFortyQEightMtKFourMean}{10.78}
\newcommand{\PubFortyQEightMtKFourSd}{2.21}

\newcommand{\PubFortyQEightMtPpMean}{3.16}
\newcommand{\PubFortyQEightMtPpSd}{0.01}

\newcommand{\PubFortyQEightMtTpMean}{4.61}
\newcommand{\PubFortyQEightMtTpSd}{0.02}

\newcommand{\PubFortyQEightPpCvPct}{0.29}

\newcommand{\PubFortySpecVerifiedPositions}{20,480}
\newcommand{\PubFortyTotalPrompts}{40}

\newcommand{\PytestFailed}{0}
\newcommand{\PytestPassed}{296}
\newcommand{\PytestSkipped}{0}
\newcommand{\PythonVersion}{3.12.16}
\newcommand{\QEightCheckpointGiB}{27.48}

\newcommand{\QEightGateFourFiveNodeTps}{3.21}
\newcommand{\QEightGateThreeBlockTps}{1.73}

\newcommand{\QEightPrefillBlockTps}{53.1}
\newcommand{\QEightPrefillOverlapTps}{117.6}

\newcommand{\QEightSpecSixKFourTps}{6.77}
\newcommand{\QEightSpecSixKFourTtftMs}{2,812}
\newcommand{\QEightSpecSixSpeedup}{2.18}

\newcommand{\QEightStageFusionSpeedup}{1.86}

\newcommand{\QFourAdaptiveSpeedupPp}{1.26}

\newcommand{\QFourAdaptiveTps}{7.22}
\newcommand{\QFourAdaptiveTtftMs}{4,853}
\newcommand{\QFourCheckpointGiB}{14.95}

\newcommand{\QFourGateFourOverlapTps}{5.73}
\newcommand{\QFourGateThreeBlockTps}{2.68}
\newcommand{\QFourOverlapTtftMs}{4,333}
\newcommand{\QFourPrefillBlockTps}{62.0}
\newcommand{\QFourPrefillOverlapTps}{117.6}
\newcommand{\QFourStageFusionSpeedup}{2.14}

\newcommand{\RelayGigECpuPct}{0.26}

\newcommand{\RelayGigERssMiB}{19.3}
\newcommand{\RelayGigERxPkts}{4,316}

\newcommand{\RelayTbBootBytes}{0}
\newcommand{\RelayTbCpuPct}{0.17}
\newcommand{\RelayTbDecPerTrialMiB}{4.33}
\newcommand{\RelayTbPerTrialMiB}{9.40}
\newcommand{\RelayTbPrePerTrialMiB}{5.08}
\newcommand{\RelayTbRateMBs}{0.49}
\newcommand{\RelayTbRevBytes}{0}
\newcommand{\RelayTbRssMiB}{23.9}
\newcommand{\RelayTbRxPkts}{2,353}
\newcommand{\RelayTbSteadyBytes}{49,305,600}
\newcommand{\RelayTbSteadyMB}{49.3}

\newcommand{\RowOracleRows}{64}
\newcommand{\ShardAuditLayers}{64}
\newcommand{\SmallDraftCheckpointGiB}{0.58}
\newcommand{\StockFiveQEightGigERssMiB}{4,516}
\newcommand{\StockFiveQEightGigESwapMiB}{1,556}

\newcommand{\StockFiveQEightGigETpsSdThree}{0.001}
\newcommand{\StockFiveQEightGigETpsThree}{3.517}
\newcommand{\StockFiveQEightGigETtft}{2,374}
\newcommand{\StockFiveQEightGigETtftSd}{16}
\newcommand{\StockFiveQEightTbRssMiB}{4,298}
\newcommand{\StockFiveQEightTbSwapMiB}{1,556}
\newcommand{\StockFiveQEightTbTps}{3.55}

\newcommand{\StockFiveQEightTbTpsSdThree}{0.003}
\newcommand{\StockFiveQEightTbTpsThree}{3.548}
\newcommand{\StockFiveQEightTbTtft}{2,340}
\newcommand{\StockFiveQEightTbTtftSd}{27}

\newcommand{\StockFiveQFourGigESwapMiB}{1,556}

\newcommand{\StockFiveQFourGigETpsSdThree}{0.003}
\newcommand{\StockFiveQFourGigETpsThree}{6.469}
\newcommand{\StockFiveQFourGigETtft}{3,523}
\newcommand{\StockFiveQFourGigETtftSd}{47}
\newcommand{\StockFiveTbVsGigEPct}{0.87}

\newcommand{\TbCliffThreeHopRatio}{59.1}
\newcommand{\TbCliffTwoHopRatio}{25.9}

\newcommand{\TbOneHopBwFiveTwelveGbps}{11.88}

\newcommand{\TbOneHopBwFourMGbps}{11.01}

\newcommand{\TbOneHopCtrlRttMs}{0.310}
\newcommand{\TbOneHopRttSixFourMs}{0.670}
\newcommand{\TbStallDirs}{28}
\newcommand{\TbStallMtuFifteenMaxKiB}{19.8}
\newcommand{\TbStallMtuFifteenMinKiB}{15.6}
\newcommand{\TbStallMtuNineKMaxKiB}{122.3}
\newcommand{\TbStallMtuNineKMinKiB}{96.1}

\newcommand{\TbThreeHopBwFourMMbps}{186}

\newcommand{\TbThreeHopJumboGain}{5.21}
\newcommand{\TbThreeHopMtuFifteenBwFourMMbps}{36}
\newcommand{\TbThreeHopRttSixFourMs}{7.45}

\newcommand{\TbTwoHopBwFourMMbps}{424}

\newcommand{\TbTwoHopJumboGain}{6.05}
\newcommand{\TbTwoHopMtuFifteenBwFourMMbps}{70}
\newcommand{\TbTwoHopRttSixFourMs}{2.88}
\newcommand{\TbVsGigERatio}{12.0}

\newcommand{\TraceMatchKFourFullReqRatio}{3.18}
\newcommand{\TraceMatchKFourOffStageOneMaxS}{0.75}
\newcommand{\TraceMatchKFourOffStageOneMinS}{0.61}
\newcommand{\TraceMatchKFourOffStageTwoMaxS}{1.50}
\newcommand{\TraceMatchKFourOffStageTwoMinS}{1.26}
\newcommand{\TraceMatchKFourOffTps}{2.88}
\newcommand{\TraceMatchKFourROneOffMs}{1,392.0}
\newcommand{\TraceMatchKFourROneRatio}{1.70}
\newcommand{\TraceMatchKFourROneWarmMs}{820.5}
\newcommand{\TraceMatchKFourROneWarmStageOneMs}{364}
\newcommand{\TraceMatchKFourRTwoOffMs}{1,430.4}
\newcommand{\TraceMatchKFourRTwoOffStageOneMs}{378}
\newcommand{\TraceMatchKFourRTwoOffStageThreeMs}{515}
\newcommand{\TraceMatchKFourRTwoOffStageTwoMs}{416}
\newcommand{\TraceMatchKFourRTwoRatio}{5.08}
\newcommand{\TraceMatchKFourRTwoWarmMs}{281.5}
\newcommand{\TraceMatchKFourRTwoWarmStageMaxMs}{87}
\newcommand{\TraceMatchKFourRTwoWarmStageMinMs}{70}
\newcommand{\TraceMatchKFourWarmTps}{9.18}

\newcommand{\VarDecompMoeAdapDecCvPct}{0.73}

\newcommand{\VarDecompMoeKThreeDecCvPct}{0.73}
\newcommand{\VarDecompMoeKThreeDecPromptSdS}{1.32}

\newcommand{\VarDecompMoeKThreeReqPromptSdS}{1.53}
\newcommand{\VarDecompQEightKFiveDecCvPct}{0.95}
\newcommand{\VarDecompQEightKFiveDecPromptSdS}{3.44}
\newcommand{\VarDecompQEightKFiveReqCvPct}{1.11}
\newcommand{\VarDecompQEightKFiveReqPromptSdS}{4.85}
\newcommand{\VarDecompQEightKFourDecCvPct}{0.40}

\newcommand{\VarDecompQEightKFourReqCvPct}{0.67}

\newcommand{\VarDecompRepeatExact}{64}
\newcommand{\VarDecompRepeatRuns}{64}
\newcommand{\WiredLimitMiB}{12,800}

\newcommand{\sys}{\textsc{MiniMesh}\xspace}
\newcommand{\eg}{e.g.,\xspace}
\newcommand{\ie}{i.e.,\xspace}

\providecommand{\MiniMeshIntroArtifactFootnote}{}
\providecommand{\MiniMeshArtifactStatement}{%
  We commit to releasing the \sys runtime source code, benchmark harness, frozen SHA-256 JSON archives, and end-to-end reproduction instructions publicly upon acceptance and publication.%
}

\begin{document}

\title[\sys: Distributed LLM Inference on Commodity Apple Silicon]{\sys: Breaking Interconnect, DVFS, and Routing Walls for Distributed LLM Inference on Commodity Apple Silicon Clusters}

\author{YinChing Zhao}
\affiliation{%
  \institution{Basis Bilingual School Shenzhen}
  \city{Shenzhen}
  \country{China}
}
\email{YinChing.Zhao16003-bbsz@basischina.com}

\author{YangKuang Ou}
\affiliation{%
  \institution{Basis Bilingual School Shenzhen}
  \city{Shenzhen}
  \country{China}
}
\email{Yang-Kuang.Ou602994-bbsz@basischina.com}

\author{Kenny Gao}
\affiliation{%
  \institution{Basis Bilingual School Shenzhen}
  \city{Shenzhen}
  \country{China}
}
\email{Kenny.gao90514-bbsz@basischina.com}

\author{Yuanjie Wu}
\affiliation{%
  \institution{Basis Bilingual School Shenzhen}
  \city{Shenzhen}
  \country{China}
}
\email{Yuanjie.Wu602339-bbsz@basischina.com}

\renewcommand{\shortauthors}{Zhao et al.}

\begin{abstract}
Serving dense (\QEightCheckpointGiB\,GiB 8-bit 27B) and sparse Mixture-of-Experts (\MoeCheckpointGiB\,GiB 4-bit 35B-A3B) models interactively across \ClusterNodes$\times$\NodeRamGiB\,GiB Apple M4 Mac minis exposes three hardware and software walls that break datacenter parallelism:
(1)~a \emph{dual-speed Thunderbolt~4 (TB4) cliff}, where macOS L3 forwarding collapses \TbOneHopBwFourMGbps\,Gbps 1-hop links \TbCliffTwoHopRatio$\times$--\TbCliffThreeHopRatio$\times$ to \TbTwoHopBwFourMMbps--\TbThreeHopBwFourMMbps\,Mbps---slower than Gigabit Ethernet (\GigEBwFiveTwelveMbps\,Mbps);
(2)~an \emph{M4 two-stage GPU DVFS collapse} after \DvfsOnsetTFiveMs--\DvfsOnsetTOneMs\,ms of pipeline idleness (\DvfsFreqTOneZeroMHz$\to$\DvfsFreqTOneSevenOffMHz\,MHz at 7\,ms in 100\,ms telemetry; \DvfsTOneStageOneRatio$\times$--\DvfsTFiveStageOneRatio$\times$ Stage-1, \DvfsTFiveStageTwoRatio$\times$ at \DvfsStageTwoGapMs\,ms), causing naive tensor parallelism to regress below pipeline parallelism (\HtenQEightTpOffTps\,tok/s); and
(3)~an \emph{MoE prefill-to-decode routing shift}, where prefill Top-16 experts capture only \PubFortyMoePerPromptDecOnPrefMean\%$\pm$\PubFortyMoePerPromptDecOnPrefSd\% of decode dispatches per prompt (\PubFortyMoePoolDecOnPref\% pooled across \PubFortyTotalPrompts\ public prompts) while Expert Parallelism inflates decode wire traffic \MoeWireRatioEpOverPp$\times$.

We present \sys, a distributed MLX runtime co-designed around these walls via a 100\% 1-hop \emph{1~Draft + ($\text{TP}{=}2\times\text{PP}{=}3$)} dual-fabric ring, \emph{Single-Pass Snapshot Rollback (SSR)} for $(K{+}1)$ speculative verification (\OptOneCommitMinMs--\OptOneCommitMaxMs\,ms/round zero-weight-read commit), and \emph{decode-only GPU keep-warm} with conservative UMA admission control.
Across 10 trials on \ClusterNodes\ M4 nodes (\texttt{orig-64}), \sys reaches \HtenQEightKFourDecTps$\pm$\HtenQEightKFourDecTpsSd\,tok/s on 27B \texttt{q8} (\HtenQEightSpeedupStockTb$\times$ over 5-trial stock \texttt{mlx.distributed} TB4; \HtenQEightSpecEnergySavingsPct\% lower GPU energy/tok than non-speculative TP under keep-warm) and \HtenMoeKThreeTps$\pm$\HtenMoeKThreeTpsSd\,tok/s on 35B-A3B (\HtenMoeKThreeSpeedupPp$\times$ over unprofiled \texttt{PP=7}; \HtenMoeKThreeSpeedupEp$\times$ over \texttt{EP=7}) where stock \texttt{mlx\_lm} fails disk admission.
Across \PubFortyTotalPrompts\ public prompts (\texttt{Pub40-128}), \sys averages \PubFortyQEightAllKFiveMean$\pm$\PubFortyQEightAllKFiveSd\,tok/s on \texttt{q8} (\PubFortyQEightAllKFiveSpeedPp$\times$ vs.\ \texttt{PP=7}) and \PubFortyMoeAllAdapMean$\pm$\PubFortyMoeAllAdapSd\,tok/s on 35B-A3B (\PubFortyMoeAllAdapSpeedPp$\times$ vs.\ unprofiled \texttt{PP=7}; \PubFortyMoeHeAdapMean\,tok/s / \PubFortyMoeHeAdapSpeedPp$\times$ on HumanEval), preserving 100\% within-topology bitwise parity and matched \CtqHePassPp/10 HumanEval pass rates across \texttt{PP=7} and \texttt{TP$\times$PP}.
\end{abstract}

\maketitle

\section{Introduction}
\label{sec:intro}

Local, privacy-preserving serving of 27B--35B open-weight language models---spanning both dense hybrid linear/full-attention architectures and sparse Mixture-of-Experts (MoE) checkpoints---is increasingly attractive on clusters of commodity Apple Silicon desktops.
Seven base-model \NodeRamGiB\,GiB Apple M4 Mac minis pool \ClusterRamGiB\,GiB of high-bandwidth unified memory (UMA) at a fraction of the capital cost, acoustic footprint, and idle wattage of a single datacenter GPU server, while exposing native 40\,Gb/s Thunderbolt~4 (TB4) ports alongside standard Gigabit Ethernet (\texttt{en0}).
Yet running real \QEightCheckpointGiB\,GiB 8-bit dense (27B \texttt{q8}) and \MoeCheckpointGiB\,GiB sparse MoE (35B-A3B) checkpoints interactively across such a cluster is unexpectedly brittle.
Stock \texttt{mlx.distributed}~\cite{hannun2023mlx} delivers only \StockFiveQEightTbTps\,tok/s across 5 warmed trials on 7-node \texttt{q8} (\texttt{orig-64}) over TB4 (while driving \StockFiveQEightTbSwapMiB\,MiB of host swap and requiring a single user-space TCP relay on the \texttt{mini03}--\texttt{mini04} edge that forwards \RelayTbSteadyMB\,MB unidirectionally from \texttt{mini04} to \texttt{mini03} across steady-state inference at \RelayTbCpuPct\% CPU), and fails outright to admit \texttt{35B-A3B} on disk-constrained nodes.

\begin{figure*}[t]
  \centering
  \includegraphics[width=0.95\textwidth]{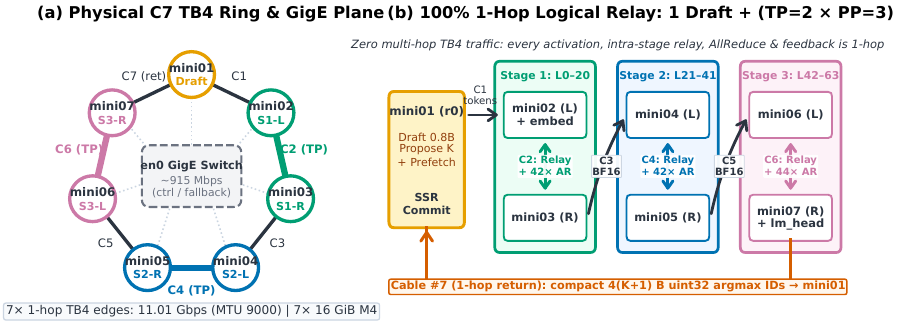}
  \caption{\sys physical dual-fabric $C_7$ Thunderbolt~4 ring (\TbOneHopBwFourMGbps\,Gbps 1-hop edges, MTU~9000) paired with switched Gigabit Ethernet (\texttt{en0}, \GigEBwFiveTwelveMbps\,Mbps), and its 100\% 1-hop \emph{1~Draft + ($\text{TP}=2 \times \text{PP}=3$)} logical relay path eliminating all multi-hop TB4 traffic.}
  \label{fig:topology}
\end{figure*}

Worse, directly porting textbook datacenter parallelism---Tensor Parallelism (TP), Pipeline Parallelism (PP), Expert Parallelism (EP), and speculative decoding~\cite{shoeybi2019megatron,leviathan2023speculative}---onto commodity macOS hardware does not merely underperform; it actively \emph{regresses}.
Through systematic physical-cluster characterization across \ClusterNodes\ wired M4 Mac minis (Figure~\ref{fig:topology}a), we uncover three under-documented hardware and software walls that govern distributed UMA inference:

\begin{enumerate}
  \item \textbf{The Dual-Speed Thunderbolt~4 Cliff (Wall~1).}
  Without an external TB4 switch, a 7-node closed $C_7$ ring relies on macOS IPv4 L3 forwarding between non-adjacent hosts.
  While direct 1-hop TB4 cables sustain \TbOneHopBwFourMGbps\,Gbps (\TbVsGigERatio$\times$ switched GigE), traversing just one or two intermediate hosts triggers a \TbCliffTwoHopRatio$\times$--\TbCliffThreeHopRatio$\times$ collapse to \TbTwoHopBwFourMMbps--\TbThreeHopBwFourMMbps\,Mbps---making multi-hop TB4 \emph{slower than switched Gigabit Ethernet} (\GigEBwFiveTwelveMbps\,Mbps).

  \item \textbf{Two-Stage M4 GPU DVFS Collapse Under Pipeline Bubbles (Wall~2).}
  Apple M4 GPUs aggressively down-clock during millisecond-scale idle gaps: controlled sweeps reveal a sharp Stage-1 clock and latency cliff after just \DvfsOnsetTFiveMs--\DvfsOnsetTOneMs\,ms of idleness (100\,ms \texttt{macmon} active GPU frequency drops from \DvfsFreqTOneZeroMHz\ to \DvfsFreqTOneSevenOffMHz\,MHz at 7\,ms alongside a \DvfsTOneStageOneRatio$\times$--\DvfsTFiveStageOneRatio$\times$ latency jump, Pearson $r{=}\DvfsFreqTOneOffRMinTwo/\DvfsFreqTOneOffRMinThree$), followed by a \DvfsTFiveStageTwoRatio$\times$ Stage-2 cliff at \DvfsStageTwoGapMs\,ms.
  Because every serial pipeline stage waits for downstream stages to return the next token, naive $\text{TP}{=}2\times\text{PP}{=}3$ falls into a self-reinforcing DVFS death spiral and regresses to \HtenQEightTpOffTps\,tok/s---slower than pure GigE \texttt{PP=7} (\HtenQEightPpTps\,tok/s).

  \item \textbf{MoE Wire Amplification and Prefill-to-Decode Routing Shift (Wall~3).}
  On 40-layer, 256-expert \texttt{35B-A3B}, \texttt{EP=7} inflates single-stream decode wire traffic by \MoeWireRatioEpOverPp$\times$ over \texttt{PP=7} (\MoeEpUniformDecodeKiBPerTok\ vs.\ \MoePpDecodeKiBPerTok\,KiB/tok).
  Moreover, while expert routing is highly skewed within each phase (per-prompt Gini~\PubFortyMoePerPromptPrefGiniMean\ prefill, \PubFortyMoePerPromptDecGiniMean\ decode across \PubFortyTotalPrompts\ public prompts), the identity of hot experts shifts abruptly from prefill to decode: Prefill Top-16 covers only \PubFortyMoePerPromptDecOnPrefTwo\%$\pm$\PubFortyMoePerPromptDecOnPrefSdTwo\% of decode dispatches per prompt---and collapses to just \PubFortyMoePoolDecOnPrefTwo\% for a static table pooled across all \PubFortyTotalPrompts\ prompts---neutralizing static prefill-profiled hot-expert shadow replication during decode.
\end{enumerate}

Our thesis is that \emph{interactive distributed inference on commodity Apple Silicon clusters without hardware TB5 RDMA requires explicit co-design across physical ring topology, hybrid-attention speculative rollback, and software-level GPU keep-warm DVFS mitigation}.
We embody this thesis in \sys, an end-to-end distributed MLX inference runtime backed by a \PytestPassed/\PytestPassed\ passing test suite and \ManifestFilesVerified\ SHA-256-verified physical benchmark artifacts.\MiniMeshIntroArtifactFootnote

\paragraph{Contributions}
This paper makes four concrete contributions:
\begin{itemize}
  \item \textbf{Empirical Characterization of Three Commodity UMA Walls (\S\ref{sec:characterization}):}
  We provide physical-cluster measurements quantifying the \TbCliffThreeHopRatio$\times$ macOS multi-hop TB4 forwarding cliff, the \DvfsOnsetTFiveMs--\DvfsOnsetTOneMs\,ms / \DvfsStageTwoGapMs\,ms two-stage M4 GPU DVFS collapse backed by 100\,ms GPU clock telemetry (\DvfsFreqTOneZeroMHz$\to$\DvfsFreqTOneSevenOffMHz\,MHz, $r{=}\DvfsFreqTOneOffRMinTwo/\DvfsFreqTOneOffRMinThree$), and the \MoeWireRatioEpOverPp$\times$ MoE wire amplification alongside \PubFortyMoePerPromptDecOnPrefTwo\% per-prompt (\PubFortyMoePoolDecOnPrefTwo\% pooled) prefill-to-decode routing shift across \PubFortyTotalPrompts\ public prompts.

  \item \textbf{Dual-Fabric 100\% 1-Hop Topology Mapping \& Conservative UMA Admission (\S\ref{sec:design}):}
  We introduce a \emph{1~Draft + ($\text{TP}{=}2\times\text{PP}{=}3$)} chain-with-return relay (Figure~\ref{fig:topology}b) that maps every activation, group-aligned Q8 PairSum AllReduce (\PairTOneArPerCallUs--\PairTFiveArPerCallUs\,$\mu$s/call), and token return strictly onto 1-hop TB4 edges while offloading non-adjacent EP peers onto switched GigE, paired with streaming offline 3D slicing and \texttt{MemoryGovernor} live UMA admission.

  \item \textbf{Single-Pass Snapshot Rollback (SSR) \& Decode-Only Keep-Warm (\S\ref{sec:design}):}
  We design a single-pass $(K{+}1)$ speculative verifier that captures intermediate linear-attention (\texttt{GatedDeltaNet}) recurrent and convolution snapshots on the fly for \OptOneCommitMinMs--\OptOneCommitMaxMs\,ms zero-weight-read rollback with zero bonus forward passes and 100\% bitwise greedy parity within each topology (with matched \CtqHePassPp/10 sandboxed HumanEval functional pass rates across \texttt{PP=7} and \texttt{TP$\times$PP}).
  We pair it with request-scoped, decode-only GPU keep-warm that mitigates inter-stage DVFS collapse, compressing strictly matched $K{=}4$ steady-state rounds by \TraceMatchKFourRTwoRatio$\times$ (\TraceMatchKFourFullReqRatio$\times$ full-request) in aligned 7-rank Perfetto traces.

  \item \textbf{Statistically Hardened Cluster Evaluation Across Four Workload Families (\S\ref{sec:evaluation}):}
  Across 10 warmed trials on \ClusterNodes\ M4 Mac minis (\texttt{orig-64}), \sys reaches \HtenQEightKFourDecTps$\pm$\HtenQEightKFourDecTpsSd\,tok/s on dense 27B \texttt{q8} (\HtenQEightSpeedupStockTb$\times$ end-to-end over 5-trial matched stock \texttt{mlx.distributed} TB4; \HtenQEightSpeedupPp$\times$ over \texttt{PP=7}) while cutting speculative run-to-run SD \HtenQEightKFourSdCollapse$\times$ and lowering GPU-reported decode energy by \HtenQEightSpecEnergySavingsPct\% vs.\ non-speculative TP under the same keep-warm policy (\HtenQEightKFourDecJTok\ vs.\ \HtenQEightTpDecJTok\,J/tok), and reaches \HtenMoeKThreeTps$\pm$\HtenMoeKThreeTpsSd\,tok/s on \texttt{35B-A3B} (\HtenMoeKThreeSpeedupPp$\times$ over unprofiled \texttt{PP=7}; \HtenMoeKThreeSpeedupEp$\times$ over \texttt{EP=7}).
  On \texttt{Pub40-128} (HumanEval, GSM8K, MT-Bench, CNN/DailyMail), \sys averages \PubFortyQEightAllKFiveMean$\pm$\PubFortyQEightAllKFiveSd\,tok/s on \texttt{q8} (\PubFortyQEightAllKFiveSpeedPp$\times$ over \texttt{PP=7}) and \PubFortyMoeAllAdapMean$\pm$\PubFortyMoeAllAdapSd\,tok/s on \texttt{35B-A3B} (\PubFortyMoeAllAdapSpeedPp$\times$ over unprofiled \texttt{PP=7}; \PubFortyMoeHeAdapMean\,tok/s / \PubFortyMoeHeAdapSpeedPp$\times$ on HumanEval), alongside \LcEightyTotalRuns-run 2K--\LcMaxTokens\ long-context Fieller CIs and the UMA draft-size admission boundary.
\end{itemize}

\paragraph{Roadmap}
Section~\ref{sec:characterization} characterizes the three hardware walls.
Section~\ref{sec:design} details \sys's architecture, Single-Pass Snapshot Rollback (SSR), and keep-warm mechanism.
Section~\ref{sec:evaluation} evaluates end-to-end throughput, traces, public benchmarks, long-context scaling, and energy Pareto frontiers.
Sections~\ref{sec:discussion}--\ref{sec:conclusion} distill five systems design rules, review related work, and conclude.

\section{Hardware Characterization: Three Hidden Walls on Commodity UMA Clusters}
\label{sec:characterization}

To ground the design of \sys in physical cluster reality rather than datacenter assumptions, we first characterize our commodity desktop cluster across its interconnect, power-management, and sparse-routing planes.
Our testbed comprises \ClusterNodes\ identical Apple M4 Mac mini nodes (\texttt{mini01}--\texttt{mini07}), each equipped with \NodeRamGiB\,GiB of unified memory (\ClusterRamGiB\,GiB aggregate UMA) and an explicit macOS GPU wired-memory ceiling of \WiredLimitMiB\,MiB (\texttt{iogpu.wired\_limit\_mb}).
All nodes run macOS~\OsVersion, Python~\PythonVersion, MLX~\MlxVersion~\cite{hannun2023mlx}, and \texttt{mlx\_lm}~\MlxLmVersion.
The cluster is wired with two independent network fabrics (Figure~\ref{fig:topology}a): (i)~a standard switched Gigabit Ethernet control plane (\texttt{en0}), and (ii)~a 7-cable closed $C_7$ Thunderbolt~4 (TB4) ring where each node links directly to its two physical neighbors via point-to-point 40\,Gb/s IP-over-Thunderbolt interfaces configured at MTU~9000, with Thunderbolt Bridge disabled and explicit static L3 host routes over loopback \texttt{/32} endpoints.

Across microbenchmarks and real model execution on this hardware, we uncover three architectural walls that invalidate standard datacenter parallelization strategies.

\begin{figure*}[t]
  \centering
  \includegraphics[width=0.95\textwidth]{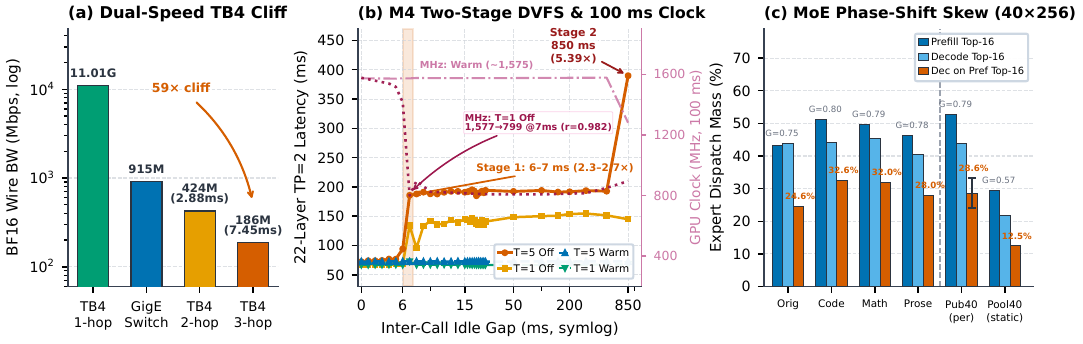}
  \caption{Three empirical walls measured on \ClusterNodes$\times$\NodeRamGiB\,GiB Apple M4 Mac minis:
  (a)~the dual-speed TB4 cliff, where macOS L3 software forwarding collapses \TbOneHopBwFourMGbps\,Gbps 1-hop bandwidth down to \TbTwoHopBwFourMMbps--\TbThreeHopBwFourMMbps\,Mbps (\TbCliffThreeHopRatio$\times$ drop), falling below switched Gigabit Ethernet (\GigEBwFiveTwelveMbps\,Mbps);
  (b)~the M4 two-stage GPU DVFS collapse across 0--\DvfsStageTwoGapMs\,ms idle gaps (left axis: Stage-1 onset at \DvfsOnsetTFiveMs--\DvfsOnsetTOneMs\,ms, \DvfsTOneStageOneRatio$\times$--\DvfsTFiveStageOneRatio$\times$; Stage-2 cliff at \DvfsStageTwoGapMs\,ms, \DvfsTFiveStageTwoRatio$\times$) overlaid with 100\,ms \texttt{macmon} active GPU clock (right axis: \DvfsFreqTOneZeroMHz$\to$\DvfsFreqTOneSevenOffMHz\,MHz at 7\,ms, $r{=}\DvfsFreqTOneOffRMinTwo$), eliminated by active GPU keep-warm;
  (c)~40$\times$256 MoE expert routing skew across four controlled domains and \texttt{Pub40-128}: per-prompt Prefill Top-16 covers only \PubFortyMoePerPromptDecOnPrefMean\%$\pm$\PubFortyMoePerPromptDecOnPrefSd\% of decode dispatches (\texttt{Pub40}), collapsing to \PubFortyMoePoolDecOnPref\% for a shared 40-prompt static shadow table (\texttt{Pool40}).}
  \label{fig:walls}
\end{figure*}

\subsection{Wall 1: The Dual-Speed Thunderbolt~4 Cliff}
\label{sec:wall_tb4}

Because each M4 Mac mini exposes three rear Thunderbolt~4 ports (two used to form our $C_7$ ring without an external TB4 switch), communication between non-adjacent nodes must traverse one or two intermediate macOS hosts via IPv4 L3 forwarding (\texttt{net.inet.ip.forwarding=1}).
Standard collective libraries assume uniform ring or mesh links whose bandwidth degrades roughly linearly with hop count.
Physical link characterization across all 21 node pairs (42 directed paths: 14 each at 1, 2, and 3 hops) reveals a far harsher cliff (Figure~\ref{fig:walls}a).

\paragraph{1-Hop Speed vs.\ Multi-Hop Collapse}
Over direct 1-hop TB4 cables at MTU~9000, BF16 activation frames sustain a median wire throughput of \TbOneHopBwFiveTwelveGbps\,Gbps at 512\,KiB (\TbOneHopBwFourMGbps\,Gbps at 4\,MiB) with a \TbOneHopCtrlRttMs\,ms control RTT and \TbOneHopRttSixFourMs\,ms 64\,KiB payload RTT---\TbVsGigERatio$\times$ faster than switched Gigabit Ethernet (\GigEBwFiveTwelveMbps\,Mbps median at 512\,KiB, \GigECtrlRttMed\,ms median control RTT).
Once traffic traverses even a single intermediate macOS host, however, performance collapses catastrophically.
With default OS TCP send buffers, 1\,MiB bursts stall across all \TbStallDirs\ multi-hop directions, delivering only \TbStallMtuFifteenMinKiB--\TbStallMtuFifteenMaxKiB\,KiB at MTU~1500 (\TbStallMtuNineKMinKiB--\TbStallMtuNineKMaxKiB\,KiB at MTU~9000) over a 2.5\,s window while intermediate host fragmentation counters and retransmissions spike.
Clamping multi-hop socket send buffers to a single negotiated MSS (1,448\,B at MTU~1500; 8,948\,B at MTU~9000) restores deterministic completion, and raising MTU from 1500 to 9000 yields a \TbTwoHopJumboGain$\times$ recovery at 2~hops (\TbTwoHopMtuFifteenBwFourMMbps\ to \TbTwoHopBwFourMMbps\,Mbps at 4\,MiB) and a \TbThreeHopJumboGain$\times$ recovery at 3~hops (\TbThreeHopMtuFifteenBwFourMMbps\ to \TbThreeHopBwFourMMbps\,Mbps).
Even after jumbo-frame tuning, macOS software L3 forwarding imposes a \TbCliffTwoHopRatio$\times$ bandwidth cliff at 2~hops (\TbTwoHopBwFourMMbps\,Mbps, \TbTwoHopRttSixFourMs\,ms 64\,KiB RTT) and a \TbCliffThreeHopRatio$\times$ cliff at 3~hops (\TbThreeHopBwFourMMbps\,Mbps, \TbThreeHopRttSixFourMs\,ms 64\,KiB RTT).
Critically, both 2-hop and 3-hop TB4 paths are \emph{slower than switched Gigabit Ethernet} (\GigEBwFiveTwelveMbps\,Mbps).

\paragraph{Design Implication 1}
Any latency-critical datapath---pipeline activation relays, tensor-parallel AllReduce, and speculative token feedback---must be mapped strictly to \emph{1-hop physical TB4 edges}.
Conversely, workloads requiring all-to-all connectivity across non-adjacent nodes (\eg Expert Parallelism) must route 1-hop neighbors over TB4 while offloading non-adjacent peers onto the switched GigE plane rather than traversing multi-hop TB4.

\subsection{Wall 2: Two-Stage UMA DVFS Collapse Under Pipeline Bubbles}
\label{sec:wall_dvfs}

A second, far less obvious wall arises from Apple Silicon's aggressive unified-memory GPU power management.
Unlike datacenter GPUs locked to sustained clock states during inference serving, consumer Apple M4 SoCs rapidly down-clock their integrated GPU and memory fabric during millisecond-scale idle gaps to conserve power.
In single-stream distributed inference, however, \emph{every} pipeline stage inherently experiences inter-call idle bubbles while downstream stages complete the remaining layers and return the next token.

\paragraph{Millisecond-Scale Onset, 100\,ms Clock Telemetry, and Two-Stage Cliff}
To isolate this phenomenon from network and scheduling noise, we ran a controlled dual-node sweep across Cable~\#2 (\texttt{mini02}$\leftrightarrow$\texttt{mini03}) executing the first 22 layers of quantized 27B \texttt{q8} under $\text{TP}=2$ with a fixed 512-token KV cache, varying the inter-call idle gap from 0 to \DvfsStageTwoGapMs\,ms at 1\,ms resolution in the 0--25\,ms onset zone (15 timed iterations/point) alongside a dedicated 100\,ms-class \texttt{macmon} frequency--latency sweep (30 timed samples/point/lane; observed median sampling interval \DvfsFreqIntervalMinTwoMs\,ms on \texttt{mini02} and \DvfsFreqIntervalMinThreeMs\,ms on \texttt{mini03}).
Figure~\ref{fig:walls}b plots median forward latency (left axis) alongside active GPU frequency from the 100\,ms sweep (right axis).
While 100\,ms hardware-counter windows still cannot pinpoint the exact sub-millisecond clock transition inside a single gap, the two signals jointly establish a tight causal link between clock down-stepping and latency inflation:
at $T{=}1$ on \texttt{mini02}, zero-gap execution runs at \DvfsFreqTOneZeroMHz\,MHz (\DvfsFreqTOneZeroMs\,ms median), whereas introducing a 7\,ms idle gap drops measured active GPU frequency to \DvfsFreqTOneSevenOffMHz\,MHz while forward latency jumps to \DvfsFreqTOneSevenOffMs\,ms (versus \DvfsFreqTOneSevenWarmMs\,ms with keep-warm active).
Across the 12-point frequency--latency sweep (0--\DvfsStageTwoGapMs\,ms), forward-window frequency drop correlates strongly with latency inflation when keep-warm is off at $T{=}1$ (Pearson $r{=}\DvfsFreqTOneOffRMinTwo$ on \texttt{mini02}, $r{=}\DvfsFreqTOneOffRMinThree$ on \texttt{mini03}), versus near-zero correlation when keep-warm holds clocks flat ($r{=}\DvfsFreqTOneWarmRMinTwo / \DvfsFreqTOneWarmRMinThree$).
At $T{=}5$, Stage-1 already drops active GPU frequency from \DvfsFreqTFiveZeroMHz\,MHz to \DvfsFreqTFiveSixOffMHz--\DvfsFreqTFiveSevenOffMHz\,MHz at 6--7\,ms; the moderate all-gap correlation ($r{=}\DvfsFreqTFiveOffRMinTwo / \DvfsFreqTFiveOffRMinThree$) reveals that the second cliff at \DvfsStageTwoGapMs\,ms adds deep-sleep wake and state re-entry latency beyond the $\sim$800\,MHz Stage-1 P-state floor.

Under back-to-back execution (0\,ms gap), the M4 GPU runs at \DvfsZeroFreqMHz\,MHz (\DvfsTFiveZeroPowerW\,W for $T{=}5$ speculative verification rows, \DvfsTOneZeroPowerW\,W for $T{=}1$ decode), completing 22 layers in \DvfsTOneZeroOffMs\,ms ($T{=}1$) and \DvfsTFiveZeroOffMs\,ms ($T{=}5$).
When passive idleness is introduced, latency suffers a sharp \emph{two-stage collapse}:
\begin{enumerate}
  \item \textbf{Stage-1 Onset (\DvfsOnsetTFiveMs--\DvfsOnsetTOneMs\,ms):} At an idle gap of just \DvfsOnsetTFiveMs\,ms ($T{=}5$) or \DvfsOnsetTOneMs\,ms ($T{=}1$), forward latency crosses $1.2\times$ baseline on both nodes, jumping within 1\,ms to a slow plateau of \DvfsTOneHundredOffMs--\DvfsTOneThreeHundredOffMs\,ms for $T{=}1$ (\DvfsTOneStageOneRatio$\times$--\DvfsTOnePeakRatio$\times$ slowdown) and \DvfsTFiveFiveHundredOffMs\,ms for $T{=}5$ (\DvfsTFiveStageOneRatio$\times$ slowdown). Simultaneously, active GPU clock halves to $\sim$\DvfsFreqTOneSevenOffMHz\,MHz and average GPU power collapses from \DvfsTFiveZeroPowerW\,W to below 1\,W (\DvfsTFiveFiftyOffPowerW\,W at 50\,ms).
  \item \textbf{Stage-2 Cliff (\DvfsStageTwoGapMs\,ms):} Once inter-call idleness reaches \DvfsStageTwoGapMs\,ms, $T{=}5$ joint verification suffers a second cliff, ballooning to \DvfsTFiveEightFiftyOffMs\,ms---a \DvfsTFiveStageTwoRatio$\times$ slowdown relative to zero-gap execution---while GPU power bottoms out at \DvfsTFiveEightFiftyOffPowerW\,W.
\end{enumerate}

\paragraph{The Positive-Feedback Pipeline Death Spiral}
Because a single forward stage on M4 takes \DvfsTOneZeroOffMs--\DvfsTFiveZeroOffMs\,ms, any 3-stage pipeline inherently exposes each rank to at least $2\times$ that stage duration in inter-stage idleness---an order of magnitude beyond the \DvfsOnsetTFiveMs--\DvfsOnsetTOneMs\,ms Stage-1 threshold.
Worse, Stage-1 slowdown lengthens every upstream and downstream stage to $\sim$\DvfsTFiveFiveHundredOffMs\,ms, stretching each rank's waiting bubble past the \DvfsStageTwoGapMs\,ms Stage-2 threshold and pushing the entire cluster into a self-reinforcing \emph{DVFS death spiral}.
Conversely, maintaining lightweight GPU activity during the wait window (dashed blue/teal curves in Figure~\ref{fig:walls}b) holds 22-layer latency flat at \DvfsTOneEightFiftyOnMs\,ms ($T{=}1$) and \DvfsTFiveEightFiftyOnMs\,ms ($T{=}5$) even across an \DvfsStageTwoGapMs\,ms gap.

\paragraph{Design Implication 2}
Naive tensor parallelism combined with pipeline parallelism ($\text{TP}\times\text{PP}$) can \emph{regress} below pure PP on Apple Silicon unless the runtime actively prevents inter-stage DVFS down-clocking.

\subsection{Wall 3: MoE Wire Amplification and Phase-Shift Routing Skew}
\label{sec:wall_moe}

Sparse Mixture-of-Experts (MoE) architectures are widely viewed as ideal for memory-constrained edge clusters because only a small fraction of parameters activates per token (\eg \texttt{Qwen3.6-35B-A3B} stores \MoeCheckpointGiB\,GiB across \MoeNumLayers\ layers with \MoeNumExperts\ routed experts per layer, activating Top-8 plus a shared expert).
However, deploying real \MoeNumLayers-layer MoE inference across \ClusterNodes\ physical M4 nodes exposes two compounding barriers to datacenter-style Expert Parallelism (EP).

\paragraph{\MoeWireRatioEpOverPp$\times$ Decode Wire Amplification (Payload vs.\ Framing Breakdown)}
We account for all application-layer bytes transmitted across all \ClusterNodes\ ranks (including frame headers, control messages, and feedback) divided by the 63 decode tokens on \texttt{orig-64} for \texttt{Qwen3.6-35B-A3B}~\cite{yang2025qwen3,qwen2026qwen35} ($H{=}\MoeHiddenSize$, so one BF16 token activation is \MoeActivationKiB\,KiB across \MoeNumLayers\ layers, Top-8 routing).
Under $\text{PP}=7$, contiguous layer slicing transmits a single BF16 activation tensor across six adjacent 1-hop stage boundaries ($6\times\MoeActivationKiB = \MoePpIdealPayloadKiB$\,KiB pure payload) plus a 4-byte token return, consuming \MoePpDecodeKiBPerTok\,KiB/token measured---\textbf{\MoePpPayloadPct\% pure activation payload} and only \MoePpControlKiB\,KiB of framing/control.
Under single-stream $\text{EP}=7$ (in our current implementation), attention and routing execute on \texttt{mini01} while all \ClusterNodes\ ranks serve their local expert shards; across \MoeNumLayers\ layers, an expected $8\times\frac{6}{7}$ remote expert dispatches per layer in both directions (dispatch plus return) yields an analytical pure-payload floor of $40\times(8\times\frac{6}{7})\times 2\times\MoeActivationKiB = \MoeEpIdealPayloadKiB$\,KiB/token, matching our measured \MoeEpUniformDecodeKiBPerTok\,KiB/token (\textbf{\MoeEpPayloadPct\% pure tensor payload} and only \MoeEpControlPct\% framing and routing metadata)---\MoeWireRatioEpOverPp$\times$ heavier than $\text{PP}=7$.
Crucially, even with ideal bidirectional per-peer dispatch deduplication (sending at most one activation copy to each unique remote peer per layer and receiving one combined return vector across our measured \MoeEpActiveRemotePeers\ active remote peers/layer), the architectural payload floor remains $40\times\MoeEpActiveRemotePeers\times 2\times\MoeActivationKiB = \MoeEpDedupFloorKiB$\,KiB/token---\textbf{\MoeEpDedupFloorRatio$\times$} $\text{PP}=7$ (\MoeEpDispOnlyDedupRatio$\times$ if only outbound dispatch is deduplicated).
Thus, the wire-traffic gap in single-stream decode is fundamental to fine-grained Top-8 EP rather than protocol header overhead.

\paragraph{Prefill-to-Decode Phase-Shift Routing Skew}
A natural remedy from datacenter MoE serving is \emph{hot-expert shadow replication}: profiling router histograms during prefill and caching the hottest remote experts locally on each rank (\MoeShadowExtraGiB\,GiB/node for 8 local shadow experts per layer).
To test whether single-phase skew translates into decode cache hits, we instrumented native \texttt{switch\_mlp} routing across all \MoeNumLayers$\times$\MoeNumExperts\ experts on four distinct prompt domains (\texttt{orig}, \texttt{code}, \texttt{math}, \texttt{prose}; Figure~\ref{fig:walls}c).
Within either phase individually, expert routing is indeed highly skewed: per-layer Gini coefficients range from \MoeOrigPrefillGini\ to \MoeCodePrefillGini\ in prefill (\MoeProseDecodeGini--\MoeOrigDecodeGini\ in decode), and each phase's own Top-16 experts (6.25\% of experts) capture \MoeOrigPrefillTopSixteenPct\%--\MoeCodePrefillTopSixteenPct\% of prefill dispatches and \MoeProseDecodeTopSixteenPct\%--\MoeMathDecodeTopSixteenPct\% of decode dispatches.
However, \emph{the identity of the hot experts shifts sharply between prefill and decode}: the Top-16 expert set selected from prefill captures only \MoeOrigDecOnPrefTopSixteenPct\%--\MoeCodeDecOnPrefTopSixteenPct\% of decode dispatches per domain, and just \MoePooledDecOnPrefTopSixteenPct\% when counts are pooled across all four domains (orange bars in Figure~\ref{fig:walls}c).
Extending router instrumentation across \PubFortyTotalPrompts\ prompts from four public benchmarks (HumanEval, GSM8K, MT-Bench, CNN/DailyMail; \texttt{Pub40} and \texttt{Pool40} in Figure~\ref{fig:walls}c) sharpens this conclusion: per prompt, within-phase skew stays high (prefill Gini~\PubFortyMoePerPromptPrefGiniMean$\pm$\PubFortyMoePerPromptPrefGiniSd, Top-16 \PubFortyMoePerPromptPrefTopSixteenMean\%; decode Gini~\PubFortyMoePerPromptDecGiniMean$\pm$\PubFortyMoePerPromptDecGiniSd, Top-16 \PubFortyMoePerPromptDecTopSixteenMean\%), yet Prefill Top-16 captures only \PubFortyMoePerPromptDecOnPrefTwo\%$\pm$\PubFortyMoePerPromptDecOnPrefSdTwo\% of decode dispatches (\PubFortyMoePerPromptMtDecOnPref\% on MT-Bench to \PubFortyMoePerPromptCnnDecOnPref\% on CNN/DailyMail).
Worse, for a single static shadow table built by pooling counts across all \PubFortyTotalPrompts\ prompts (\texttt{Pool40}, Gini~\PubFortyMoePoolPrefGini\ prefill / \PubFortyMoePoolDecGini\ decode; Top-16 \PubFortyMoePoolPrefTopSixteen\% / \PubFortyMoePoolDecTopSixteen\%), Prefill Top-16 decode coverage collapses to just \textbf{\PubFortyMoePoolDecOnPrefTwo\%}---barely double the 6.25\% uniform random baseline ($16/256$ experts).
Consequently, static prefill-profiled shadow replicas improve 7-stream concurrent prefill by \MoeEpGigEShadowPreRatio$\times$ (\MoeEpGigEShadowSevenPreTps\ vs.\ \MoeEpGigESevenPreTps\,tok/s) while \emph{degrading} 7-stream decode to \MoeEpGigEShadowDecRatio$\times$ (\MoeEpGigEShadowSevenDecTps\ vs.\ \MoeEpGigESevenDecTps\,tok/s) and shrinking single-stream decode wire volume by only \MoeEpSingleShadowWireDropPct\% (\MoeEpShadowDecodeKiBPerTok\ vs.\ \MoeEpUniformDecodeKiBPerTok\,KiB/tok, \MoeEpSingleShadowDecodeRatio$\times$ decode throughput).

\paragraph{Design Implication 3}
For interactive single-request MoE serving on commodity clusters, contiguous pipeline slicing paired with 1-hop speculative verification decisively outperforms EP, whereas EP should be reserved for high-concurrency multi-stream prefill where aggregate bisection bandwidth and hot-shadow locality amortize all-to-all coordination.

\section{\sys System Design}
\label{sec:design}

\sys is a distributed MLX inference runtime co-designed around the three physical walls characterized in Section~\ref{sec:characterization}.
Rather than porting datacenter collectives onto consumer hardware, \sys enforces four architectural invariants: (1)~conservative admission control, stage-fused Metal execution, and streaming offline 3D sharding; (2)~single-pass $(K{+}1)$ speculative verification with \emph{Single-Pass Snapshot Rollback (SSR)} for hybrid linear/full-attention models; (3)~topology-aware dual-fabric routing and a 100\% 1-hop $\text{TP}{=}2\times\text{PP}{=}3$ chain relay that eliminate all macOS L3 software forwarding on the critical path; and (4)~request-scoped, decode-only GPU keep-warm that mitigates the Apple M4 millisecond-scale DVFS collapse without requiring privileged OS clock APIs.

\subsection{Architecture Overview and Admission-Controlled Stage Fusion}
\label{sec:design_arch}

\paragraph{Coordinator--Worker Dual-Fabric Execution}
\sys separates control and data planes across the cluster's two physical fabrics (Figure~\ref{fig:topology}a).
Rank~0 (\texttt{mini01}) acts as request coordinator (and optionally hosts the \SmallDraftCheckpointGiB\,GiB 0.8B draft model in speculative topologies), while worker ranks (\texttt{mini02}--\texttt{mini07}) hold contiguous layer stages or routed expert shards.
Control-plane bootstrap, deterministic dial-order TCP handshakes, clock-offset calibration, and multi-hop fallback traffic use switched Gigabit Ethernet (\texttt{en0}); all latency-sensitive activation relays, tensor-parallel AllReduces, and token returns run over direct 1-hop $C_7$ TB4 links at MTU~9000.

\paragraph{Stage-Fused Metal Execution and Overlap BF16}
In naive distributed MLX execution, evaluating each transformer layer eagerly and copying linear-attention or KV buffers between host-managed pools introduces unnecessary Metal command-buffer barriers and host copies.
\sys binds directly to native \texttt{KVCache} and \texttt{ArraysCache} containers inside lazy Metal computation graphs whose evaluation granularity matches the stage's communication topology:
(i)~in \textbf{pure \texttt{PP} stages} (no intra-stage TP), all layers in a stage form one fused lazy graph with strictly \emph{one \texttt{mx.eval} at the stage boundary} over both the outgoing BF16 activation tensor and all updated layer caches;
(ii)~in \textbf{\texttt{TP=2} stages}, \sys fuses all projections, norms, activations, and rotary/DeltaNet ops \emph{between consecutive row-parallel \texttt{PairSum} AllReduces}, materializing at each AllReduce boundary (2~\texttt{mx.eval} points per layer; 42--44 per stage) so BF16 partial sums traverse the persistent \texttt{TCP\_NODELAY} TB4 socket directly with zero redundant intermediate host copies.
During steady-state decode, greedy \texttt{argmax} executes on the final stage so only a 4-byte \texttt{uint32} token ID returns to rank~0 (instead of a \DenseVocabSize-entry FP32 logit vector).
Together, pure-PP stage fusion and compact token feedback lift 3-node \texttt{q4} decode by \QFourStageFusionSpeedup$\times$ (\QFourGateThreeBlockTps\ to \QFourGateFourOverlapTps\,tok/s) and 5-node \texttt{q8} decode by \QEightStageFusionSpeedup$\times$ (\QEightGateThreeBlockTps\ to \QEightGateFourFiveNodeTps\,tok/s) with bitwise 64/64 greedy parity.
During prefill, \sys pipelines 64-token (or 32-token MoE) microbatches asynchronously in lossless BF16 (\emph{Overlap BF16}), keeping adjacent stages simultaneously busy and nearly doubling prefill throughput on both \texttt{q4} (\QFourPrefillBlockTps\ to \QFourPrefillOverlapTps\,tok/s) and \texttt{q8} (\QEightPrefillBlockTps\ to \QEightPrefillOverlapTps\,tok/s) without the token divergence caused by lossy INT8 activation quantization.

\paragraph{\texttt{MemoryGovernor} Conservative Admission Control and 3D Slicing}
Consumer UMA nodes share a tight \NodeRamGiB\,GiB physical pool with macOS kernel and user services; exceeding live headroom or the \WiredLimitMiB\,MiB wired GPU ceiling triggers swap thrashing or Metal allocator failures.
Before loading weights, \sys runs a two-phase admission protocol: the coordinator computes a header-only partition plan from safetensors metadata, and every worker $r$ checks its local budget against live OS memory telemetry sampled at startup:
\begin{equation}
  M_{\text{wt}}^{(r)} + M_{\text{cache}}^{(r)}(L_{\max}, K_{\max}) + M_{\text{scr}}^{(r)}
  \le \alpha \min\!\big(M_{\text{wired}}^{(r)}, M_{\text{avail}}^{(r)}\big),
  \label{eq:governor}
\end{equation}
where $M_{\text{wt}}^{(r)}$ is local stage weight residency, $M_{\text{cache}}^{(r)}$ budgets KV pages up to context length $L_{\max}$ plus all $(K_{\max}{+}1)$ linear-attention state slots (1~live committed state plus $K_{\max}$ additional speculative rollback snapshots), $M_{\text{scr}}^{(r)}$ reserves activation, QMV, and keep-warm Metal scratch, $M_{\text{wired}}^{(r)}$ is the macOS GPU wired ceiling (\WiredLimitMiB\,MiB), $M_{\text{avail}}^{(r)}$ is the startup snapshot of live OS-available/reclaimable RAM, and $\alpha{=}0.85$ reserves 15\% OS headroom.
Workers commit to an identical admission signature via a ring barrier before mapping weights, providing conservative admission control that empirically prevents OOM and swap spikes across all evaluated runs (Section~\ref{sec:eval_e2e} and~\ref{sec:eval_generalization}).
To overcome the disk-capacity wall that blocks stock \texttt{mlx\_lm} on \MoeCheckpointGiB\,GiB \texttt{35B-A3B}, \sys ships a streaming offline 3D slicer that reads multi-shard checkpoints tensor-by-tensor at low peak RSS, slicing contiguous layer ranges for PP or partitioning 3D \texttt{switch\_mlp} expert stacks along axis~0 (plus optional prefill-profiled shadow deltas) for EP, and publishes per-node stage packages with SHA-256 receipts.

\subsection{Single-Pass Snapshot Rollback (SSR) for Hybrid Attention}
\label{sec:design_opt1}

\begin{figure*}[t]
  \centering
  \includegraphics[width=0.95\textwidth]{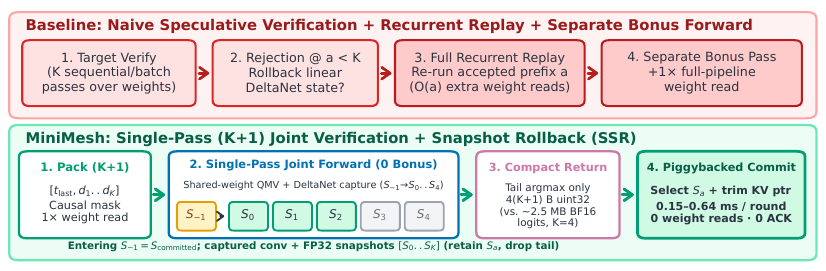}
  \caption{Naive speculative verification with recurrent replay and separate bonus passes (top) vs.\ \sys's Single-Pass Snapshot Rollback (SSR) over $(K{+}1)$ packed rows (bottom). Starting from committed state $S_{-1}$, \sys captures lightweight per-step linear-attention snapshots $[S_0,\dots,S_K]$ in-pass, eliminating weight re-reads and bonus passes to commit accepted prefixes in \OptOneCommitMinMs--\OptOneCommitMaxMs\,ms/round.}
  \label{fig:option1}
\end{figure*}

Modern hybrid models such as Qwen3.5/3.6~\cite{yang2025qwen3,qwen2026qwen35} interleave standard grouped-query full attention (every fourth layer) with linear-attention \emph{Gated DeltaNet} layers~\cite{yang2024gated} that maintain an in-place depthwise convolutional tail $C$ and an FP32 recurrent state matrix $R$.
While standard Transformer KV caches roll back trivially by decrementing a sequence-length offset pointer, Gated DeltaNet overwrites $(C, R)$ on every token transition.
Naive speculative decoding over hybrid architectures (Figure~\ref{fig:option1}, top) therefore suffers two crippling penalties on memory-bandwidth-bound Apple Silicon: (i)~on any partial rejection at accepted prefix $a < K$, the runtime must revert to a pre-round checkpoint and \emph{replay} the $a$ accepted tokens through all linear layers, incurring $O(a)$ extra weight reads; and (ii)~producing the corrected target token after rejection requires a separate bonus pipeline forward ($+1\times$ full-pipeline weight read).

\paragraph{Single-Pass $(K{+}1)$ Joint Verification and In-Pass Snapshot Capture}
\sys eliminates both penalties through \emph{Single-Pass Snapshot Rollback (SSR)} (Figure~\ref{fig:option1}, bottom; formalized in Algorithm~\ref{alg:option1}).
At the start of a verification round, let $\text{base\_pos}$ denote the exclusive end offset of the already-committed prefix \emph{before} consuming the last emitted token $t_{\text{last}}$, and let $S_{-1} = (C_{-1}, R_{-1}) = S_{\text{committed}}$ denote each linear layer's live committed state entering the round.
Rank~0 packs $[t_{\text{last}}, d_1, \dots, d_K]$ into a single $(K{+}1)$-row microbatch $X \in \mathbb{R}^{(K+1)\times H}$ (where row~$0$ consumes $t_{\text{last}}$ at position $\text{base\_pos}$, and row~$i \in \{1,\dots,K\}$ consumes candidate $d_i$ at position $\text{base\_pos}{+}i$).
Each target stage executes \emph{one} forward pass across its layers:
\begin{itemize}
  \item \textbf{Shared-Weight QMV Projections:} All linear projections (QKV, gate/up/down MLP, or MoE routed+shared experts) invoke \texttt{AffineQMV}$(X, W_\ell)$, reading quantized weights $W_\ell$ from unified memory \emph{once} for all $(K{+}1)$ packed rows via an exact schedule that preserves single-token SIMD group-accumulation order---yielding \OptOneAmortizationFactor$\times$ local 5-row weight-read amortization (\OptOneStageFiveTokMs\,ms for 5 rows vs.\ \OptOneStageOneTokMs\,ms for 1 row) with bitwise parity against sequential token-by-token execution.
  \item \textbf{In-Pass DeltaNet Snapshot Capture \& Causal GQA:} Within each Gated DeltaNet layer, the projected $(q, k, v, \alpha, \beta) \in \mathbb{R}^{(K+1)\times\cdot}$ tensors are stepped sequentially in causal row order $i \in \{0,\dots,K\}$ starting from $(C_{-1}, R_{-1}) = \text{cache}[\ell].\text{state}$, producing per-row outputs $Y_i$ and intermediate state tuples $S_i = (C_i, R_i)$.
  The post-attention residual hidden state $X_{\text{attn}} = X + \text{OutProj}(Y)$ then enters the layer's dense MLP or sparse MoE block.
  Full GQA layers evaluate all $(K{+}1)$ packed rows concurrently under a lower-triangular causal attention mask over $[0, \text{base\_pos}{+}K]$ and append $(K{+}1)$ keys/values to \texttt{KVCache}.
  On 27B \texttt{q8} (48 linear layers), each state tuple $(C_i, R_i)$ occupies $\sim$3.06\,MiB/layer (3.00\,MiB FP32 recurrent matrix plus $\sim$0.06\,MiB conv tail): retaining $K{=}4$ additional rollback snapshots adds $\sim$588\,MiB cluster-wide on top of the $\sim$147\,MiB live committed state, for a total of $(K{+}1){=}5$ linear-attention state slots ($\sim$734\,MiB cluster-wide) budgeted in $M_{\text{cache}}^{(r)}$ in Equation~\ref{eq:governor}.
  \item \textbf{Zero-Bonus, Zero-ACK Piggybacked Commit:} Only the tail rank ($s{=}P$) runs \texttt{LMHead} across all $(K{+}1)$ rows to compute greedy argmax tokens $\hat{Y}_0, \dots, \hat{Y}_K$---simultaneously verifying drafts ($\hat{Y}_0 \stackrel{?}{=} d_1, \dots, \hat{Y}_{K-1} \stackrel{?}{=} d_K$) and producing the bonus/correction token $\hat{Y}_a$ in one pass---and sends $4(K{+}1)$ bytes of \texttt{uint32} IDs over Cable~\#7 to \texttt{mini01}.
  Rank~0 finds the longest accepted prefix $a \in \{0,\dots,K\}$, emits $[d_1, \dots, d_a, \hat{Y}_a]$, sets $t_{\text{last}} \gets \hat{Y}_a$ (not yet consumed by target caches), and piggybacks $c_{\text{next}} = a{+}1$ (the number of committed rows) onto the header of the \emph{next} verification round.
  Upon receiving $c_{\text{prev}} = a_{\text{prev}}{+}1$ on the next round header, every target stage installs $S_{a_{\text{prev}}} = \text{snap}[\ell][c_{\text{prev}}{-}1]$ into its live \texttt{ArraysCache}, trims its \texttt{KVCache} offset to $\text{base\_pos}_{\text{prev}} + c_{\text{prev}} = \text{base\_pos}_{\text{prev}} + a_{\text{prev}} + 1$, and drops unused tail references---taking \textbf{\OptOneCommitMinMs--\OptOneCommitMaxMs\,ms/round} with \textbf{zero weight reads, zero bonus forwards, and zero extra commit RTT}.
\end{itemize}

\begin{algorithm}[t]
\caption{Single-Pass Snapshot Rollback (SSR) for $(K{+}1)$ Verification}
\label{alg:option1}
\scriptsize
\begin{algorithmic}[1]
\Require Last emitted token $t_{\text{last}}$ (unconsumed), draft window $D = [d_1,\dots,d_K]$, prior committed row count $c_{\text{prev}} \in \{1,\dots,K{+}1\} \cup \{\bot\}$
\Statex \textbf{Target Stage $s \in \{1,\dots,P\}$ (upon receiving round header):}
\If{$c_{\text{prev}} \neq \bot$} \Comment{Piggybacked $O(1)$ commit (0 wt reads)}
  \ForAll{layer $\ell \in \text{stage}(s)$}
    \If{$\ell$ is GatedDeltaNet}
      \State $\text{cache}[\ell].\text{state} \gets \text{snap}[\ell][c_{\text{prev}} - 1]$;\; clear $\text{snap}[\ell]$
    \Else \Comment{Full GQA attention}
      \State $\text{cache}[\ell].\text{offset} \gets \text{base\_pos} + c_{\text{prev}}$
    \EndIf
  \EndFor
\EndIf
\State $\text{base\_pos} \gets \text{committed\_len}$ \Comment{Exclusive end offset before $t_{\text{last}}$}
\State $X \gets \text{RecvOrEmbed}([t_{\text{last}}, d_1, \dots, d_K]) \in \mathbb{R}^{(K+1)\times H}$
\ForAll{layer $\ell \in \text{stage}(s)$} \Comment{1$\times$ wt read (per-AR eval in TP=2)}
  \If{$\ell$ is GatedDeltaNet}
    \State $(q,k,v,\alpha,\beta) \gets \text{AffineQMV}(X, W_\ell)$ \Comment{Packed $(K{+}1)$-row QMV}
    \State $(C_{-1}, R_{-1}) \gets \text{cache}[\ell].\text{state}$ \Comment{Entering committed state $S_{-1}$}
    \For{$i = 0$ \textbf{to} $K$} \Comment{Sequential recurrence across rows $0..K$}
      \State $(Y_i, C_i, R_i) \gets \text{DeltaUpd}(q_i,k_i,v_i,\alpha_i,\beta_i;\, C_{i-1},R_{i-1})$
      \State $\text{snap}[\ell][i] \gets (C_i, R_i)$ \Comment{Capture $S_i$ (post rows $0..i$)}
    \EndFor
    \State $X_{\text{attn}} \gets X + \text{OutProj}(Y)$;\; $X \gets X_{\text{attn}} + \text{MLP\_or\_MoE}(X_{\text{attn}})$
  \Else \Comment{Full GQA with causal mask over $[0, \text{base\_pos}{+}K]$}
    \State $X \gets \text{CausalGQA\_and\_MLP}(X, W_\ell, \text{cache}[\ell], \text{mask}_{\text{causal}})$
  \EndIf
\EndFor
\State \textbf{eval\_stage}$(X, \text{snap}, \text{cache})$ \Comment{1 barrier in PP; final stage flush in TP=2}
\If{$s = P$} \Comment{Tail rank scores all $(K{+}1)$ rows}
  \State $\hat{Y} \gets \text{argmax}(\text{LMHead}(X)) \in \mathbb{Z}^{K+1}$
  \State \textbf{Send}($\hat{Y}$, $4(K{+}1)$\,B \texttt{uint32}) $\to$ Rank 0
\Else
  \State \textbf{SendBF16}($X$) $\to$ Stage $s{+}1$
\EndIf
\Statex \textbf{Coordinator Rank 0:}
\State $a \gets \max\{j \in [0, K] : \forall m < j,\; \hat{Y}_m = d_{m+1}\}$
\State Emit $[d_1, \dots, d_a, \hat{Y}_a]$;\; $t_{\text{last}} \gets \hat{Y}_a$;\; $c_{\text{next}} \gets a{+}1$
\end{algorithmic}
\end{algorithm}

\begin{table}[t]
  \centering
  \caption{Worked SSR trace for $K{=}2$ with packed rows $[t_{\text{last}}, d_1, d_2]$ entering at $\text{base\_pos}{=}B$ and state $S_{-1}$. In every case, $\hat{Y}_a$ is emitted and becomes the next round's unconsumed $t_{\text{last}}$.}
  \label{tab:opt1_worked}
  \scriptsize
  \setlength{\tabcolsep}{3.0pt}
  \begin{tabular}{@{}clllll@{}}
    \toprule
    \textbf{Case} & \textbf{Condition} & \textbf{Emitted} & \textbf{Next $t_{\text{last}}$} & \textbf{Retained} & \textbf{KV Offset} \\
    \midrule
    $a{=}0$ & $\hat{Y}_0 \neq d_1$ & $[\hat{Y}_0]$ & $\hat{Y}_0$ & $S_0$ (post $t_{\text{last}}$) & $B{+}1$ \\
    $a{=}1$ & $\hat{Y}_0{=}d_1,\;\hat{Y}_1 \neq d_2$ & $[d_1, \hat{Y}_1]$ & $\hat{Y}_1$ & $S_1$ (post $t_{\text{last}}, d_1$) & $B{+}2$ \\
    $a{=}2$ & $\hat{Y}_0{=}d_1,\;\hat{Y}_1{=}d_2$ & $[d_1, d_2, \hat{Y}_2]$ & $\hat{Y}_2$ & $S_2$ (post $t_{\text{last}}, d_1, d_2$) & $B{+}3$ \\
    \bottomrule
  \end{tabular}
\end{table}

Table~\ref{tab:opt1_worked} illustrates all three outcomes for a $K{=}2$ verification window entering at $\text{base\_pos}{=}B$: because snapshot $S_a$ captures the exact state after consuming $[t_{\text{last}}, d_1, \dots, d_a]$, the newly corrected or bonus token $\hat{Y}_a$ is never double-applied and enters row~0 of the subsequent round.

\paragraph{Confidence-Gated Adaptive-$K$ and Background Prefetch}
While target stages verify the current window, \texttt{mini01} overlaps optimistic draft prefetching on its local 0.8B model (applying the same SSR commit/rollback to its own draft cache upon verification feedback).
For domains with volatile draft accuracy, \sys also supports confidence-gated \emph{Adaptive-$K$}: rank~0 computes FP32 top-1 softmax probability on each drafted token and halts the rollout once confidence drops below threshold $\tau$ (default $\tau{=}0.60$, bounded within $[K_{\min}, K_{\max}]$), gating background prefetch on leaf confidence.
Both fixed-$K$ and Adaptive-$K$ share the exact same SSR state-capture engine across dense \texttt{qwen3\_5} and sparse \texttt{qwen3\_5\_moe} targets.

\subsection{Topology-Aware Dual-Fabric Routing and 100\% 1-Hop $\text{TP}{=}2\times\text{PP}{=}3$ Relay}
\label{sec:design_topo}

To defeat Wall~1's \TbCliffThreeHopRatio$\times$ macOS multi-hop TB4 cliff (Section~\ref{sec:wall_tb4}), \sys exposes topology-aware placement across both sparse and dense workloads.

\paragraph{Dual-Fabric Routing for All-to-All MoE EP}
When serving high-concurrency Expert Parallelism across all 7 nodes, every rank must communicate with all 6 peers.
Rather than routing non-adjacent peers across 2- or 3-hop macOS L3 software forwarding (\TbTwoHopBwFourMMbps--\TbThreeHopBwFourMMbps\,Mbps), \sys consults the cluster's physical adjacency table at socket creation: the 7 directly cabled neighbor pairs bind to their 1-hop \TbOneHopBwFourMGbps\,Gbps TB4 endpoints (\texttt{172.30.0.x}, MTU~9000), while the 14 non-adjacent pairs bind to switched Gigabit Ethernet (\texttt{en0}, \GigEBwFiveTwelveMbps\,Mbps, \GigECtrlRttMed\,ms RTT).
Each connection verifies both source and peer interface addresses at handshake time, and 1-MSS send-buffer clamping is engaged only when pure multi-hop TB4 routing is explicitly requested.

\paragraph{100\% 1-Hop $\text{TP}{=}2\times\text{PP}{=}3$ Chain Relay}
For interactive dense 27B \texttt{q8} inference, scaling beyond pure pipeline bandwidth requires Tensor Parallelism ($\text{TP}{=}2$) across three pipeline stages ($\text{PP}{=}3$) paired with a dedicated draft node on \texttt{mini01}.
\sys maps the three TP pairs strictly onto non-overlapping physical 1-hop cables---Stage~1 on \texttt{mini02}$\leftrightarrow$\texttt{mini03} (Cable~\#2, layers 0--20), Stage~2 on \texttt{mini04}$\leftrightarrow$\texttt{mini05} (Cable~\#4, layers 21--41), and Stage~3 on \texttt{mini06}$\leftrightarrow$\texttt{mini07} (Cable~\#6, layers 42--63)---forming a logical chain-with-return over the physical $C_7$ ring (Figure~\ref{fig:topology}b and Table~\ref{tab:relay_map}):
\begin{equation*}
  \small
  \underbrace{\texttt{01}}_{\text{Draft}} \xrightarrow{\text{C1}}
  \underbrace{\texttt{02}\!\overset{\text{C2}}{\leftrightarrow}\!\texttt{03}}_{\text{S1 (TP=2)}} \xrightarrow{\text{C3}}
  \underbrace{\texttt{04}\!\overset{\text{C4}}{\leftrightarrow}\!\texttt{05}}_{\text{S2 (TP=2)}} \xrightarrow{\text{C5}}
  \underbrace{\texttt{06}\!\overset{\text{C6}}{\leftrightarrow}\!\texttt{07}}_{\text{S3 (TP=2)}} \xrightarrow{\text{C7}}
  \texttt{01}.
\end{equation*}
Within each stage, the left lane receives the incoming stage input and relays it to its right partner over the intra-stage TB4 cable, both lanes compute their half of every attention and MLP block with 1-hop PairSum AllReduces, and the right lane forwards the reduced stage output over the single outgoing inter-stage cable to the next stage's left lane.
Not a single activation, AllReduce, or control byte ever traverses a 2-hop or 3-hop path.

\begin{table}[t]
  \centering
  \caption{Logical chain-with-return communication mapping on the physical $C_7$ TB4 ring for 7-node \texttt{1 Draft + (TP=2$\times$PP=3)}. Every edge is strictly a 1-hop physical TB4 cable.}
  \label{tab:relay_map}
  \scriptsize
  \setlength{\tabcolsep}{2.2pt}
  \begin{tabular}{@{}llll@{}}
    \toprule
    \textbf{Role / Stage} & \textbf{Receives From} & \textbf{Intra-Stage TB4} & \textbf{Sends Next} \\
    \midrule
    Draft (\texttt{01}) & \texttt{07} (C7, $4(K{+}1)$\,B) & Local 0.8B draft & \texttt{02} (C1, tokens) \\
    S1 (\texttt{02--03}, L0--20) & \texttt{01}$\to$\texttt{02} (C1) & C2: in + 42$\times$ AR & \texttt{03}$\to$\texttt{04} (C3) \\
    S2 (\texttt{04--05}, L21--41) & \texttt{03}$\to$\texttt{04} (C3) & C4: in + 42$\times$ AR & \texttt{05}$\to$\texttt{06} (C5) \\
    S3 (\texttt{06--07}, L42--63) & \texttt{05}$\to$\texttt{06} (C5) & C6: in + 44$\times$ AR & \texttt{07}$\to$\texttt{01} (C7) \\
    \bottomrule
  \end{tabular}
\end{table}

\paragraph{Group-Aligned Q8 Sharding and Dedicated PairSum AllReduce}
Because 8-bit MLX weights pack four 8-bit weights per \texttt{uint32} word with shared BF16 scales and biases over groups of 64 inputs, \sys shards all column-parallel projections (GQA \texttt{q/k/v\_proj}, DeltaNet \texttt{in\_proj\_qkv}, \texttt{z/a/b}, and depthwise conv channels, SwiGLU \texttt{gate/up\_proj}) evenly by heads/channels, and shards all row-parallel projections (\texttt{o\_proj}, DeltaNet \texttt{out\_proj}, SwiGLU \texttt{down\_proj}) along input widths strictly divisible by 64.
Each TP pair opens a dedicated persistent full-duplex \texttt{TCP\_NODELAY} socket verified on its 1-hop TB4 subnet; between consecutive row-parallel projections, all attention/MLP ops stay fused in a single lazy Metal graph and materialize directly at each \texttt{PairSum} boundary (2~\texttt{mx.eval} points per layer; 42--44 reductions per stage, 128 total), exchanging contiguous BF16 partial sums via zero-copy \texttt{sendmsg} (10,240\,B per token per direction).
Both lanes accumulate the two BF16 partial sums in fixed rank order on a local FP32 stream before casting back to BF16 and adding the residual---halving wire traffic relative to FP32 AllReduce while guaranteeing deterministic cross-lane bit equality and \PairTOneArPerCallUs--\PairTFiveArPerCallUs\,$\mu$s latency per AllReduce.
To prevent subtle M4 QMM kernel-scheduling divergence when halving column-projection widths during prefill, \sys pads affected local batch shapes to preserve the unsharded QMM reduction order without sending extra wire bytes.

\subsection{Request-Scoped Decode-Only GPU Keep-Warm}
\label{sec:design_keepwarm}

Section~\ref{sec:wall_dvfs} demonstrated that Apple M4 GPUs enter Stage-1 DVFS downclocking after just \DvfsOnsetTFiveMs--\DvfsOnsetTOneMs\,ms of idle time and collapse \DvfsTFiveStageTwoRatio$\times$ at \DvfsStageTwoGapMs\,ms---and macOS provides no user-space API to pin GPU frequency states.
\sys mitigates this DVFS collapse in pure software through \emph{request-scoped, decode-only GPU keep-warm}.

\paragraph{Mechanism and Safety Bounds}
Each target rank pre-admits a 2.25\,MiB scratch allocation ($768\times 768$ FP16 matrices) inside \texttt{MemoryGovernor}.
During prefill, keep-warm remains strictly disabled so that pipelined prefill microbatches experience zero GPU contention.
As soon as rank~0 receives the first output token and dispatches the first decode control header, waiting target ranks enable active keep-warm while polling their incoming activation socket: each poll iteration submits and evaluates one lightweight synchronous $768\times 768$ FP16 Metal matmul, checks socket readiness immediately upon kernel completion, and exits the wait loop as soon as upstream bytes arrive.
To bound power consumption and preserve fault tolerance, active keep-warm is capped at a 500\,ms safety timeout per wait window (falling back to passive blocking if a peer stalls) and terminates automatically when a request finishes---sustaining native memory-bandwidth compute (\FastStageComputeMinMs--\FastStageComputeMaxMs\,ms/stage) during interactive decode while returning to $<1$\,W GPU idle power between user requests.

\section{Evaluation}
\label{sec:evaluation}

We evaluate \sys on our \ClusterNodes-node Apple M4 cluster to answer five questions:
(1)~How much end-to-end decode throughput does \sys gain over pipeline parallelism, Expert Parallelism, and stock \texttt{mlx.distributed} across dense and sparse models?
(2)~How does decode-only GPU keep-warm dismantle the M4 DVFS death spiral inside a real 7-rank execution trace?
(3)~What cross-domain evidence do speculative throughput gains, Single-Pass Snapshot Rollback (SSR) exactness, and 2K--16K prefill sweeps show across four public workload families?
(4)~Where does the UMA draft-model admission boundary lie under \texttt{MemoryGovernor}?
(5)~What is the empirical GPU-only energy--latency trade-off of keep-warm and dual-fabric MoE routing?

\subsection{Experimental Setup and Verification Protocol}
\label{sec:eval_setup}

\paragraph{Hardware, Models, Workloads, and Trial Counts}
All benchmarks execute on the \ClusterNodes$\times$\NodeRamGiB\,GiB Apple M4 cluster characterized in Section~\ref{sec:characterization} (macOS~\OsVersion, Python~\PythonVersion, MLX~\MlxVersion, \texttt{mlx\_lm}~\MlxLmVersion, \WiredLimitMiB\,MiB wired limit).
We evaluate three Qwen3.5/3.6 target checkpoints~\cite{yang2025qwen3,qwen2026qwen35} spanning hybrid linear/full-attention dense models and sparse MoE:
(i)~Dense 27B 4-bit (\texttt{q4}, \QFourCheckpointGiB\,GiB safetensors, \DenseNumLayers\ layers, 3-node deployment);
(ii)~Dense 27B 8-bit (\texttt{q8}, \QEightCheckpointGiB\,GiB safetensors, \DenseNumLayers\ layers, 7-node deployment); and
(iii)~Sparse \texttt{Qwen3.6-35B-A3B} 4-bit (\MoeCheckpointGiB\,GiB full repository, \MoeNumLayers\ layers, \MoeNumExperts\ routed experts, Top-8, 7-node deployment).
Speculative configurations pair all targets with a shared-vocabulary (\DenseVocabSize\ tokens) 0.8B 4-bit draft model (\SmallDraftCheckpointGiB\,GiB, \texttt{small}) resident on \texttt{mini01}; we additionally test a 9B 8-bit draft (\texttt{xmid}, \DraftXmidWeightGiB\,GiB weights) to probe the admission boundary.

We label each workload explicitly by prompt set, trial count, and output length to avoid conflating 64- and 128-token runs:
\begin{itemize}
  \item \textbf{\texttt{orig-64} (10 warmed trials/config; 5 warmed trials for stock MLX):} Primary ablations, GPU-only energy measurements, and external baseline comparisons use a fixed \PromptOrigTokens-token operational reasoning prompt generating 64 greedy tokens, reporting trial mean$\pm$sample SD and 95\% $t$-intervals across 10 independent warmed trials (5 warmed trials for unmodified stock \texttt{mlx.distributed} with phase-marked relay byte counters).
  \item \textbf{4-Domain 128-Token Micro-Ablation (1 trial each):} Four controlled prompts (\texttt{orig-128}, \texttt{code-128}, \texttt{math-128}, and \texttt{prose-128}; \PromptOrigTokens, \PromptCodeTokens, \PromptMathTokens, and \PromptProseTokens\ input tokens) generating 128 greedy tokens.
  \item \textbf{\texttt{Pub40-128} (40 deterministic prompts + 8$\times$3 variance decomposition):} Four workload families drawn deterministically (10 prompts each) from HumanEval~\cite{chen2021humaneval}, GSM8K~\cite{cobbe2021gsm8k}, MT-Bench~\cite{zheng2023mtbench}, and CNN/DailyMail~\cite{nallapati2016cnndm}, generating 128 greedy tokens with unprofiled \texttt{PP=7} baselines for both \texttt{q8} and \texttt{35B-A3B} (plus a separate router-probed \texttt{35B-A3B} pass solely for 40-prompt histograms). All $\pm$ dispersion values in Table~\ref{tab:public40} and Figure~\ref{fig:gen_pareto}a report \emph{across-prompt sample SD} ($n{=}10$/dataset, $n{=}40$ pooled); an 8-prompt$\times$3-trial repeat subset (\VarDecompRepeatRuns\ repeat runs across all four speculative modes) explicitly separates runtime jitter from prompt-content variance.
  \item \textbf{Multi-Trial Long-Context Prefill Sweep (\LcEightyTotalRuns\ runs):} 2,048 to \LcMaxTokens\ prompt tokens across microbatch sizes 32 and 128 in alternating GigE/TB4 pairs ($n{=}3$ pairs/config for \texttt{q8}, $n{=}5$ pairs/config for unprofiled \texttt{35B-A3B}; 16 greedy tokens each), reporting paired Fieller 95\% confidence intervals on TB4/GigE TTFT ratios.
\end{itemize}

\paragraph{External Baseline}
We compare directly against unmodified stock \texttt{mlx.distributed} / \texttt{mlx\_lm}~\MlxLmVersion\ pipeline parallelism launched via \texttt{mlx.launch} over both switched GigE and the $C_7$ TB4 ring on \texttt{orig-64} (5 warmed trials/config), using identical prompt token IDs, 64-token prefill chunks, and greedy decoding.

\paragraph{Correctness, Numerical Parity, and Artifact Release}
Every number in this paper is exported programmatically from our frozen, SHA-256-verified artifact archives (\ManifestFilesVerified/\ManifestFilesVerified\ files verified across \texttt{v1.0}--\texttt{v1.2}, git tag \texttt{\GitTag}, commit \texttt{\GitCommitShort}) alongside a \PytestPassed/\PytestPassed\ passing MLX test suite (\PytestFailed\ failures, \PytestSkipped\ skipped).
\MiniMeshArtifactStatement{}
Speculative execution achieves \textbf{100\% bitwise-exact within-topology parity} across every suite: 10/10 trials on every \texttt{orig-64} row, \MpSpecTargetExactRuns/\MpSpecTotalRuns\ runs on the controlled four-domain sweep, \PubFortyTotalPrompts/\PubFortyTotalPrompts\ prompts across all four speculative modes plus the router-probed \texttt{35B} pass on \texttt{Pub40-128} (\PubFortySpecVerifiedPositions/\PubFortySpecVerifiedPositions\ speculative token positions against each mode's own non-speculative target: \texttt{TP$\times$PP} for \texttt{q8}, unprofiled \texttt{PP=7} for \texttt{35B-A3B}), \VarDecompRepeatExact/\VarDecompRepeatRuns\ repeat-trial runs, and \LogitProbeExact/\LogitProbePairs\ paired \texttt{q8} logit-capture toggle checks.
Similarly, all \LcEightyExactRuns/\LcEightyTotalRuns\ long-context GigE vs.\ TB4 runs (2K--\LcMaxTokens\ tokens) match 16/16 generated tokens identically.
To account transparently for cross-topology greedy divergence between \texttt{PP=7} and \texttt{TP=2$\times$PP=3} on \texttt{q8} (\CtqExactPrompts/\CtqTotalPrompts\ exact prompts and \CtqExactPos/\CtqTotalPos\ matching positions on \texttt{Pub40-128}; audited functionally and at first-divergence logit margins in Section~\ref{sec:eval_generalization}), we also validated our row-parallel BF16 partial-sum reduction against an independent single-node layer-by-layer oracle on \texttt{orig-64}: after aligning column-projection QMM reduction ordering across all \ShardAuditLayers\ layers, the unsharded oracle reproduces all \RowOracleRows/\RowOracleRows\ full-vocabulary (\RowOracleRows$\times$\DenseVocabSize) FP32 logit vectors bitwise for \texttt{PP=7}, while the row-split BF16-sum oracle reproduces all \RowOracleRows/\RowOracleRows\ logit vectors bitwise for \texttt{TP=2$\times$PP=3}.
Cross-topology token differences therefore reflect solely deterministic BF16 rounding at near-tied argmax margins rather than rollback or transport errors.

\subsection{End-to-End Throughput and External Baseline Comparison}
\label{sec:eval_e2e}

\begin{table*}[t]
  \centering
  \caption{End-to-end 3-node and 7-node decode throughput (mean$\pm$sample SD), TTFT, speedup, host swap peak, and GPU-only decode energy on \texttt{orig-64} (10 warmed trials/config for flagship \sys rows; 5 warmed trials for stock \texttt{mlx.distributed}; 10/10 exact 64/64 parity on every \sys row), alongside peak \texttt{Pub40-128} domain means (10 prompts each). All comparisons against stock \texttt{mlx.distributed} are strictly matched on \texttt{orig-64}.}
  \label{tab:headline}
  \scriptsize
  \setlength{\tabcolsep}{3.4pt}
  \begin{tabular}{@{}llrrrrrr@{}}
    \toprule
    \textbf{Model} & \textbf{Configuration (Workload, Trials)} & \textbf{Fabric} & \textbf{TTFT (ms)} & \textbf{Decode (tok/s)} & \textbf{vs.\ Own PP} & \textbf{Swap (MiB)} & \textbf{GPU J/tok} \\
    \midrule
    \multirow{3}{*}{Dense 27B \texttt{q4} (3N)}
      & Stock \texttt{mlx.distributed} PP (\texttt{orig-64}, 5t) & GigE & \StockFiveQFourGigETtft$\pm$\StockFiveQFourGigETtftSd & \StockFiveQFourGigETpsThree$\pm$\StockFiveQFourGigETpsSdThree & --- & \StockFiveQFourGigESwapMiB & --- \\
      & \sys PP=3 Overlap (\texttt{orig-64}, 2t) & GigE & \QFourOverlapTtftMs & \QFourGateFourOverlapTps & 1.00$\times$ & \MinimeshPeakSwapMiB & --- \\
      & \sys 1+2 Adaptive Spec ($\tau{=}0.60$, \texttt{orig-64}, 2t) & GigE & \QFourAdaptiveTtftMs & \QFourAdaptiveTps & \QFourAdaptiveSpeedupPp$\times$ & \MinimeshPeakSwapMiB & --- \\
    \midrule
    \multirow{9}{*}{Dense 27B \texttt{q8} (7N)}
      & Stock \texttt{mlx.distributed} PP (\texttt{orig-64}, 5t) & GigE (relay) & \StockFiveQEightGigETtft$\pm$\StockFiveQEightGigETtftSd & \StockFiveQEightGigETpsThree$\pm$\StockFiveQEightGigETpsSdThree & --- & \StockFiveQEightGigESwapMiB & --- \\
      & Stock \texttt{mlx.distributed} PP (\texttt{orig-64}, 5t) & TB4 (relay) & \StockFiveQEightTbTtft$\pm$\StockFiveQEightTbTtftSd & \StockFiveQEightTbTpsThree$\pm$\StockFiveQEightTbTpsSdThree & --- & \StockFiveQEightTbSwapMiB & --- \\
      & \sys PP=7 Overlap (\texttt{orig-64}, 10t) & TB4 C7 & \HtenQEightPpTtft$\pm$\HtenQEightPpTtftSd & \HtenQEightPpTpsThree$\pm$\HtenQEightPpTpsSdThree & 1.00$\times$ & \MinimeshPeakSwapMiB & --- \\
      & \sys 1+6 Spec $K{=}4$ (\texttt{orig-64}, 2t) & GigE & \QEightSpecSixKFourTtftMs & \QEightSpecSixKFourTps & \QEightSpecSixSpeedup$\times$ & \MinimeshPeakSwapMiB & --- \\
      & \sys $\text{TP}=2{\times}\text{PP}=3$ No KW (\texttt{orig-64}, 10t) & TB4 C7 & \HtenQEightTpOffTtft$\pm$\HtenQEightTpOffTtftSd & \HtenQEightTpOffTpsThree$\pm$\HtenQEightTpOffTpsSdThree & \HtenQEightTpOffVsPp$\times$ & \MinimeshPeakSwapMiB & \HtenQEightTpOffJTokThree \\
      & \sys $\text{TP}=2{\times}\text{PP}=3$ + KW (\texttt{orig-64}, 10t) & TB4 C7 & \HtenQEightTpDecTtft$\pm$\HtenQEightTpDecTtftSd & \HtenQEightTpDecTpsThree$\pm$\HtenQEightTpDecTpsSdThree & \HtenQEightTpDecVsPp$\times$ & \MinimeshPeakSwapMiB & \HtenQEightTpDecJTokThree \\
      & \sys 1+TP $K{=}4$ No KW (\texttt{orig-64}, 10t) & TB4 C7 & \HtenQEightKFourOffTtft$\pm$\HtenQEightKFourOffTtftSd & \HtenQEightKFourOffTpsThree$\pm$\HtenQEightKFourOffTpsSdThree & \HtenQEightKFourOffVsPp$\times$ & \MinimeshPeakSwapMiB & \HtenQEightKFourOffJTokThree \\
      & \sys 1+TP $K{=}4$ + KW (\texttt{orig-64}, 10t) & TB4 C7 & \HtenQEightKFourDecTtft$\pm$\HtenQEightKFourDecTtftSd & \textbf{\HtenQEightKFourDecTpsThree$\pm$\HtenQEightKFourDecTpsSdThree} & \textbf{\HtenQEightSpeedupPp$\times$} & \MinimeshPeakSwapMiB & \textbf{\HtenQEightKFourDecJTokThree} \\
      & \sys 1+TP $K{=}5$ + KW (\texttt{Pub40} GSM8K, 10p) & TB4 C7 & --- & \textbf{\PubFortyQEightGsmKFiveMean$\pm$\PubFortyQEightGsmKFiveSd} & \textbf{\PubFortyQEightGsmKFiveSpeedPp$\times$} & \MinimeshPeakSwapMiB & --- \\
    \midrule
    \multirow{5}{*}{Sparse 35B-A3B (7N)}
      & Stock \texttt{mlx\_lm} PP & TB4 & \multicolumn{5}{c}{\emph{Infeasible: disk OOM on \texttt{mini06} (\MoeStockMinReqGiB\,GiB req $>$ \MoeStockMiniSixUsableGiB\,GiB usable above \MoeStockMiniSixFloorGiB\,GiB floor)}} \\
      & \sys EP=7 Uniform (\texttt{orig-64}, 2t) & GigE & --- & \MoeEpUniformTps & \MoeEpVsPpSeven$\times$ & \MinimeshPeakSwapMiB & --- \\
      & \sys PP=7 Unprofiled (\texttt{orig-64}, 10t) & TB4 C7 & \HtenMoePpTtft$\pm$\HtenMoePpTtftSd & \HtenMoePpTpsThree$\pm$\HtenMoePpTpsSdThree & 1.00$\times$ & \MinimeshPeakSwapMiB & --- \\
      & \sys 1+6 Spec $K{=}3$ (\texttt{orig-64}, 10t) & TB4 C7 & \HtenMoeKThreeTtft$\pm$\HtenMoeKThreeTtftSd & \textbf{\HtenMoeKThreeTpsThree$\pm$\HtenMoeKThreeTpsSdThree} & \textbf{\HtenMoeKThreeSpeedupPp$\times$} & \MinimeshPeakSwapMiB & --- \\
      & \sys 1+6 Adap (\texttt{orig-64} 10t / \texttt{Pub40} HE 10p) & TB4 C7 & \HtenMoeAdapTtft$\pm$\HtenMoeAdapTtftSd\ / --- & \HtenMoeAdapTps\ / \textbf{\PubFortyMoeHeAdapMean} & \HtenMoeAdapSpeedupPp$\times$ / \textbf{\PubFortyMoeHeAdapSpeedPp$\times$} & \MinimeshPeakSwapMiB & --- \\
    \bottomrule
  \end{tabular}
\end{table*}

\begin{figure*}[t]
  \centering
  \includegraphics[width=0.95\textwidth]{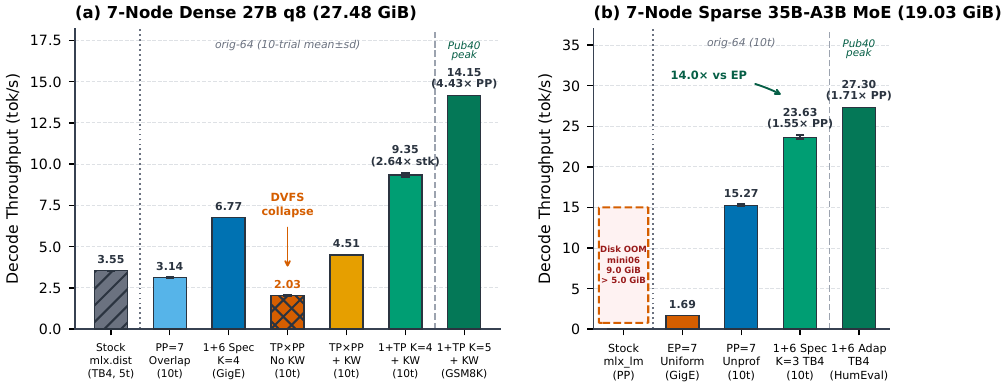}
  \caption{End-to-end ablation waterfall across \ClusterNodes\ Apple M4 nodes for (a)~Dense 27B \texttt{q8} (\QEightCheckpointGiB\,GiB), contrasting 5-trial stock \texttt{mlx.distributed} TB4 (\StockFiveQEightTbTps\,tok/s on \texttt{orig-64}) against \sys's 10-trial progression through the DVFS collapse (\HtenQEightTpOffTps\,tok/s) and keep-warm + speculative rescue (\HtenQEightKFourDecTps$\pm$\HtenQEightKFourDecTpsSd\,tok/s on \texttt{orig-64}, \HtenQEightSpeedupStockTb$\times$ end-to-end over stock; \PubFortyQEightGsmKFiveMean\,tok/s on \texttt{Pub40} GSM8K, \PubFortyQEightGsmKFiveSpeedPp$\times$ over PP=7), and (b)~Sparse 35B-A3B MoE (\MoeCheckpointGiB\,GiB), highlighting stock \texttt{mlx\_lm} disk infeasibility on \texttt{mini06}, 10-trial \HtenMoeKThreeSpeedupPp$\times$ speedup over unprofiled PP=7 (\HtenMoeKThreeSpeedupEp$\times$ over EP=7), and \PubFortyMoeHeAdapMean\,tok/s (\PubFortyMoeHeAdapSpeedPp$\times$ over PP=7) on \texttt{Pub40} HumanEval.}
  \label{fig:waterfall}
\end{figure*}

Table~\ref{tab:headline} and Figure~\ref{fig:waterfall} trace the cumulative impact of each architectural intervention across dense and sparse models.

\paragraph{Dense 27B \texttt{q4} (3 Nodes) and \texttt{q8} (7 Nodes)}
On 3-node \texttt{q4} (\texttt{orig-64}), \sys's adaptive-confidence speculative decoding (\QFourAdaptiveTps\,tok/s) outperforms \sys \texttt{PP=3} (\QFourGateFourOverlapTps\,tok/s) by \QFourAdaptiveSpeedupPp$\times$ and 5-trial stock \texttt{mlx.distributed} (\StockFiveQFourGigETpsThree$\pm$\StockFiveQFourGigETpsSdThree\,tok/s) by \HtenQFourAdaptiveSpeedupStock$\times$.
On 7-node \texttt{q8} (\QEightCheckpointGiB\,GiB, \texttt{orig-64}), pure pipeline parallelism is memory-bandwidth bound at \HtenQEightPpTpsThree$\pm$\HtenQEightPpTpsSdThree\,tok/s (95\% CI [\HtenQEightPpTpsCiLoThree, \HtenQEightPpTpsCiHiThree]).
Adding SSR single-pass speculative verification over GigE (\texttt{1+6}, $K{=}4$) more than doubles throughput to \QEightSpecSixKFourTps\,tok/s (\QEightSpecSixSpeedup$\times$ over GigE \texttt{PP=7}).
However, migrating to 1-hop TB4 $\text{TP}=2\times\text{PP}=3$ \emph{without} keep-warm falls directly into Wall~2: non-speculative TP collapses to \HtenQEightTpOffTpsThree$\pm$\HtenQEightTpOffTpsSdThree\,tok/s (95\% CI [\HtenQEightTpOffTpsCiLoThree, \HtenQEightTpOffTpsCiHiThree])---slower than pure \texttt{PP=7}---while speculative \texttt{1+TP} $K{=}4$ without keep-warm exhibits severe bimodal DVFS instability, averaging only \HtenQEightKFourOffTpsThree$\pm$\HtenQEightKFourOffTpsSdThree\,tok/s (95\% CI [\HtenQEightKFourOffTpsCiLoThree, \HtenQEightKFourOffTpsCiHiThree]; min \HtenQEightKFourOffTpsMin, max \HtenQEightKFourOffTpsMax\,tok/s) as trials oscillate between Stage-2 and Stage-1 DVFS plateaus.
Enabling decode-only GPU keep-warm rescues non-speculative $\text{TP}=2\times\text{PP}=3$ by \HtenQEightTpKwRescue$\times$ to \HtenQEightTpDecTpsThree$\pm$\HtenQEightTpDecTpsSdThree\,tok/s (95\% CI [\HtenQEightTpDecTpsCiLoThree, \HtenQEightTpDecTpsCiHiThree], \HtenQEightTpDecVsPp$\times$ over \texttt{PP=7}), and combining keep-warm with 1-hop \texttt{1+TP} speculative verification lifts matched \texttt{orig-64} throughput to \textbf{\HtenQEightKFourDecTpsThree$\pm$\HtenQEightKFourDecTpsSdThree\,tok/s} (95\% CI [\HtenQEightKFourDecTpsCiLoThree, \HtenQEightKFourDecTpsCiHiThree]; $K{=}5$: \HtenQEightKFiveDecTpsThree$\pm$\HtenQEightKFiveDecTpsSdThree\,tok/s)---cutting run-to-run SD by \textbf{\HtenQEightKFourSdCollapse$\times$}, achieving \textbf{\HtenQEightSpeedupPp$\times$ over \sys \texttt{PP=7}} and \textbf{\HtenQEightSpeedupStockTb$\times$ end-to-end over 5-trial stock \texttt{mlx.distributed} TB4} (\StockFiveQEightTbTpsThree$\pm$\StockFiveQEightTbTpsSdThree\,tok/s).
On \texttt{Pub40-128} GSM8K, \texttt{1+TP} ($K{=}5$) reaches \PubFortyQEightGsmKFiveMean$\pm$\PubFortyQEightGsmKFiveSd\,tok/s (\PubFortyQEightGsmKFiveSpeedPp$\times$ over \texttt{PP=7}).

\paragraph{Stock \texttt{mlx.distributed} Operational Constraints and Relay Byte Audit}
Running unmodified stock \texttt{mlx.distributed} across 7 nodes (5 timed trials/fabric) revealed three operational hazards that \sys avoids by construction:
(i)~on both GigE and TB4, stock 7-node ring initialization stalled on inbound TCP handshakes to \texttt{mini04} even though the exact same interfaces passed all \ClusterMeshProbes/\ClusterMeshProbes\ full-mesh link probes (Section~\ref{sec:wall_tb4}) and every \sys direct-TCP run without issue; to benchmark unmodified stock MLX/\texttt{mlx\_lm} code faithfully, we placed a single user-space TCP relay on the \texttt{mini03}--\texttt{mini04} edge leaving the other six edges direct.
Phase-marked kernel and application counters confirm that this relay transfers \RelayTbBootBytes\,B during ring bootstrap/initialization and \textbf{\RelayTbSteadyBytes\,B (\RelayTbSteadyMB\,MB; \RelayTbPerTrialMiB\,MiB/trial: \RelayTbPrePerTrialMiB\,MiB prefill + \RelayTbDecPerTrialMiB\,MiB decode)} unidirectionally from \texttt{mini04} to \texttt{mini03} across all five steady-state trials (\RelayTbRevBytes\,B reverse during steady state; \RelayTbRxPkts\ TB4 / \RelayGigERxPkts\ GigE RX packets; \RelayTbRateMBs\,MB/s mean relay rate; \RelayTbCpuPct\% TB4 / \RelayGigECpuPct\% GigE weighted relay CPU; \RelayTbRssMiB / \RelayGigERssMiB\,MiB peak relay RSS).
Because steady-state TB4 (\StockFiveQEightTbTpsThree\,tok/s) and GigE (\StockFiveQEightGigETpsThree\,tok/s) differ by only \StockFiveTbVsGigEPct\% and aggregate relay throughput is $<0.5$\,MB/s, the single-edge relay does not bottleneck stock MLX;
(ii)~without \sys's live \texttt{MemoryGovernor} admission, stock \texttt{mlx.distributed} drove host swap to \StockFiveQEightTbSwapMiB\,MiB (nearly $3\times$ higher than \sys's \MinimeshPeakSwapMiB\,MiB baseline) and peaked at \StockFiveQEightGigERssMiB\,MiB RSS on GigE (\StockFiveQEightTbRssMiB\,MiB on TB4); and
(iii)~on Sparse \texttt{35B-A3B}, stock \texttt{mlx\_lm}'s \texttt{sharded\_load} requires downloading complete original safetensors shards containing shared embeddings and output heads---at least \MoeStockMinReqGiB\,GiB on \texttt{mini06}, exceeding its \MoeStockMiniSixUsableGiB\,GiB usable disk budget above the \MoeStockMiniSixFloorGiB\,GiB safety floor (\MoeStockMiniSixFreeGiB\,GiB total free).
By contrast, \sys's offline stage slicer deploys only local stage weights, leaving \texttt{mini06} well above its safety margin.

\paragraph{Sparse 35B-A3B MoE (7 Nodes)}
Confirming Wall~3 on \texttt{orig-64}, single-stream \texttt{EP=7} Uniform crawls at \MoeEpUniformTps\,tok/s due to \MoeWireRatioEpOverPp$\times$ aggregate decode wire amplification across 40 layers, whereas unprofiled contiguous \texttt{PP=7} Overlap jumps to \HtenMoePpTpsThree$\pm$\HtenMoePpTpsSdThree\,tok/s (95\% CI [\HtenMoePpTpsCiLoThree, \HtenMoePpTpsCiHiThree], \HtenMoePpTtft\,ms TTFT).
Layering 1-hop TB4 \texttt{1+6} speculative verification ($K{=}3$, SSR rollback) reaches \textbf{\HtenMoeKThreeTpsThree$\pm$\HtenMoeKThreeTpsSdThree\,tok/s} across 10 trials on \texttt{orig-64} (95\% CI [\HtenMoeKThreeTpsCiLoThree, \HtenMoeKThreeTpsCiHiThree], \HtenMoeKThreeTtft\,ms TTFT---\textbf{\HtenMoeKThreeSpeedupPp$\times$ over unprofiled \texttt{PP=7}} and \textbf{\HtenMoeKThreeSpeedupEp$\times$ over \texttt{EP=7}}), while Adaptive-$K$ reaches \HtenMoeAdapTpsThree$\pm$\HtenMoeAdapTpsSdThree\,tok/s (\HtenMoeAdapSpeedupPp$\times$) on \texttt{orig-64} and peaks at \textbf{\PubFortyMoeHeAdapMean\,tok/s} (\PubFortyMoeHeAdapSpeedPp$\times$ over unprofiled \texttt{PP=7}) on \texttt{Pub40-128} HumanEval.

\subsection{Dissecting the DVFS Rescue via Strictly Matched $K{=}4$ Perfetto Traces}
\label{sec:eval_trace}

\begin{figure*}[t]
  \centering
  \includegraphics[width=0.95\textwidth]{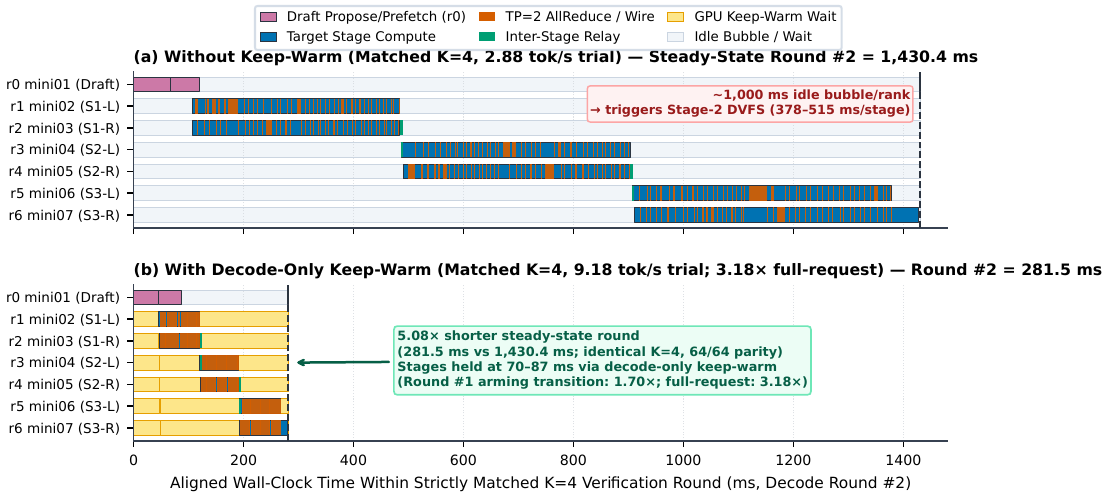}
  \caption{Aligned 7-rank Perfetto execution timelines rendered directly from strictly matched $K{=}4$ \texttt{orig-64} traces (identical candidates, identical emitted tokens, 64/64 greedy parity) on the same horizontal timescale (Decode Round~\#2): (a)~without keep-warm (\TraceMatchKFourOffTps\,tok/s trial, \TraceMatchKFourRTwoOffMs\,ms round) where $\sim$1,000\,ms inter-stage bubbles trigger Stage-2 M4 DVFS collapse (\TraceMatchKFourRTwoOffStageOneMs--\TraceMatchKFourRTwoOffStageThreeMs\,ms/stage), vs.\ (b)~with decode-only GPU keep-warm (\TraceMatchKFourWarmTps\,tok/s trial; \TraceMatchKFourFullReqRatio$\times$ full-request), compressing steady-state round duration by \TraceMatchKFourRTwoRatio$\times$ to \TraceMatchKFourRTwoWarmMs\,ms (\TraceMatchKFourRTwoWarmStageMinMs--\TraceMatchKFourRTwoWarmStageMaxMs\,ms/stage).}
  \label{fig:perfetto}
\end{figure*}

Figure~\ref{fig:perfetto} renders Decode Round~\#2 directly from two clock-aligned 7-rank Perfetto traces captured under \emph{strictly matched $K{=}4$} execution on \texttt{orig-64} (identical 4-token draft window, identical emitted tokens, 64/64 bitwise greedy parity).
On this steady-state round, decode-only GPU keep-warm compresses wall-clock round duration by \textbf{\TraceMatchKFourRTwoRatio$\times$} (\TraceMatchKFourRTwoWarmMs\,ms vs.\ \TraceMatchKFourRTwoOffMs\,ms).

In panel~(a) (without keep-warm), each target pair sits idle for $\sim$1\,s between consecutive forward passes, plunging all six M4 GPUs past the \DvfsStageTwoGapMs\,ms Stage-2 DVFS cliff: Stages~1, 2, and 3 stretch to \TraceMatchKFourRTwoOffStageOneMs\,ms, \TraceMatchKFourRTwoOffStageTwoMs\,ms, and \TraceMatchKFourRTwoOffStageThreeMs\,ms respectively, while TP AllReduce synchronization jitter swells (wide orange bars inside each compute block).
In panel~(b) (with decode-only keep-warm), lightweight synchronous GPU work (yellow bands) fills every inter-stage wait, holding all six target ranks at \TraceMatchKFourRTwoWarmStageMinMs--\TraceMatchKFourRTwoWarmStageMaxMs\,ms per stage and overlapping draft prefetch on \texttt{mini01} with Stage~1 execution.
Two nuances across the full 23-round trace explain both our steady-state and aggregate numbers candidly:
(i)~on Round~\#1 immediately after prefill, compression is \TraceMatchKFourROneRatio$\times$ (\TraceMatchKFourROneOffMs\ to \TraceMatchKFourROneWarmMs\,ms) because \texttt{decode\_only} arms only upon receiving the first decode control header, leaving Stage~1 cold at \TraceMatchKFourROneWarmStageOneMs\,ms on Round~\#1 before all three stages lock into \TraceMatchKFourRTwoWarmStageMinMs--\TraceMatchKFourRTwoWarmStageMaxMs\,ms from Round~\#2 onward; and
(ii)~in the \texttt{off} trace, Rounds~\#1--\#9 remain trapped in Stage-2 DVFS collapse (\TraceMatchKFourOffStageTwoMinS--\TraceMatchKFourOffStageTwoMaxS\,s/round) before spontaneously shifting to Stage-1 (\TraceMatchKFourOffStageOneMinS--\TraceMatchKFourOffStageOneMaxS\,s/round) on Rounds~\#10--\#23, yielding a \TraceMatchKFourFullReqRatio$\times$ full-request decode speedup (\TraceMatchKFourWarmTps\ vs.\ \TraceMatchKFourOffTps\,tok/s) and directly explaining why unmitigated $K{=}4$ exhibits bimodal 10-trial dispersion (\HtenQEightKFourOffTps$\pm$\HtenQEightKFourOffTpsSd\,tok/s) that keep-warm collapses \HtenQEightKFourSdCollapse$\times$.

\paragraph{Isolated 1-Hop TP=2 AllReduce Microbenchmark}
To verify that the 1-hop TB4 fabric itself is not a bottleneck once DVFS is mitigated, we isolated 22 layers of \texttt{q8} across Cable~\#2 (\texttt{mini02}$\leftrightarrow$\texttt{mini03}) using \sys's dedicated \texttt{TCP\_NODELAY} full-duplex sockets (44 AllReduces per forward, two per layer).
At $T{=}1$ (10,240\,B BF16 per direction), compute takes \PairTOneComputeMs\,ms and all 44 AllReduces total \PairTOneArMs\,ms (\textbf{\PairTOneArPerCallUs\,$\mu$s/call}, \PairTOneTotalMs\,ms total).
At $T{=}5$ (51,200\,B per direction), compute rises modestly to \PairTFiveComputeMs\,ms and all 44 AllReduces total \PairTFiveArMs\,ms (\textbf{\PairTFiveArPerCallUs\,$\mu$s/call}, \PairTFiveTotalMs\,ms total)---accumulating partial sums locally in FP32 with zero extra wire bytes.
Scaling these isolated 1-hop figures across three pipeline stages ($3\times\PairTFiveTotalMs$\,ms target work plus draft overlap) matches the \TraceMatchKFourRTwoWarmMs\,ms steady-state $K{=}4$ cluster round in Figure~\ref{fig:perfetto}b.

\subsection{Cross-Domain Benchmarks, Quality Audit, Long Context, and Draft Admission}
\label{sec:eval_generalization}

\begin{figure*}[t]
  \centering
  \includegraphics[width=0.95\textwidth]{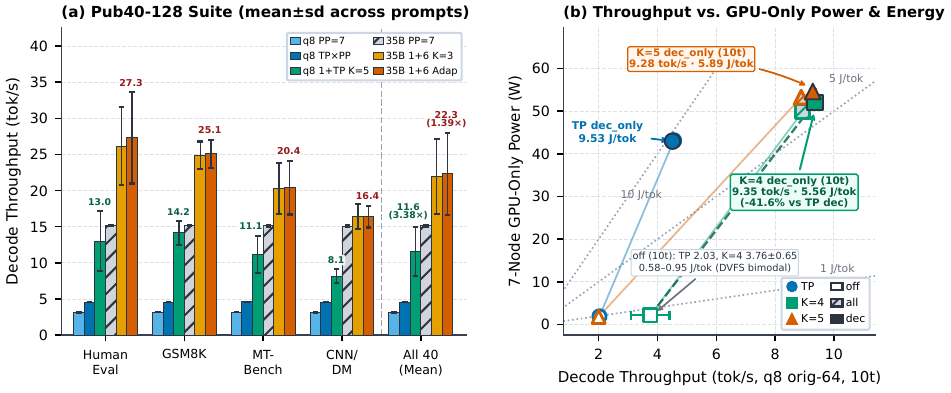}
  \caption{(a)~\texttt{Pub40-128} cross-domain decode throughput (10 prompts/dataset, mean$\pm$across-prompt sample SD, 128 greedy tokens) on HumanEval, GSM8K, MT-Bench, CNN/DailyMail, and pooled All-40 mean, showing unprofiled \texttt{35B-A3B} \texttt{PP=7} directly alongside speculative modes (\PubFortyTotalPrompts/\PubFortyTotalPrompts$\times$128/128 exact within-topology parity, \PubFortySpecVerifiedPositions\ positions); (b)~10-trial 7-node GPU-only power (W) vs.\ decode throughput (tok/s, \texttt{q8} \texttt{orig-64}) and iso-energy contours (1, 5, 10\,J/tok) across \texttt{off}, \texttt{all}, and \texttt{decode\_only} keep-warm policies, showing the bimodal SD bar on $K{=}4$ \texttt{off} and \HtenQEightSpecEnergySavingsPct\% lower GPU energy/tok for $K{=}4$ vs.\ non-speculative TP under \texttt{decode\_only}.}
  \label{fig:gen_pareto}
\end{figure*}

\begin{table*}[t]
  \centering
  \caption{\texttt{Pub40-128} cross-domain breakdown (10 deterministic prompts/dataset, 128 greedy tokens; \PubFortyTotalPrompts/\PubFortyTotalPrompts$\times$128/128 exact within-topology parity). Throughput columns report \emph{across-prompt arithmetic mean$\pm$sample SD}, whereas speedup columns report \emph{aggregate decode-time ratios} ($\sum t_{\mathrm{base}} / \sum t_{\mathrm{spec}}$, i.e., harmonic-mean throughput ratios against each model's own \emph{unprofiled} \texttt{PP=7} baseline, strictly more conservative than ratios of arithmetic means by Jensen's inequality); a separate router-probed \texttt{35B} pass (\PubFortyMoeAllProfileMean$\pm$\PubFortyMoeAllProfileSd\,tok/s, \PubFortyMoeProfLossPct\% instrumentation loss) was used strictly for Section~\ref{sec:wall_moe} histograms.}
  \label{tab:public40}
  \scriptsize
  \setlength{\tabcolsep}{2.7pt}
  \begin{tabular}{@{}lrrrrrrrr@{}}
    \toprule
    \textbf{Dataset (\texttt{Pub40})} & \textbf{q8 PP=7} & \textbf{q8 TP$\times$PP} & \textbf{q8 1+TP $K{=}4$} & \textbf{q8 1+TP $K{=}5$} & \textbf{q8 $K{=}5$/PP} & \textbf{35B PP=7 (Unp.)} & \textbf{35B 1+6 $K{=}3$ (Acc)} & \textbf{35B 1+6 Adap (Acc; /PP)} \\
    \midrule
    HumanEval (10) & \PubFortyQEightHePpMean$\pm$\PubFortyQEightHePpSd & \PubFortyQEightHeTpMean$\pm$\PubFortyQEightHeTpSd & \PubFortyQEightHeKFourMean$\pm$\PubFortyQEightHeKFourSd & \PubFortyQEightHeKFiveMean$\pm$\PubFortyQEightHeKFiveSd & \PubFortyQEightHeKFiveSpeedPp$\times$ & \PubFortyMoeHePpMean$\pm$\PubFortyMoeHePpSd & \PubFortyMoeHeKThreeMean$\pm$\PubFortyMoeHeKThreeSd\ (\PubFortyMoeHeKThreeAcceptMean\%) & \textbf{\PubFortyMoeHeAdapMean$\pm$\PubFortyMoeHeAdapSd}\ (\PubFortyMoeHeAdapAcceptMean\%; \textbf{\PubFortyMoeHeAdapSpeedPp$\times$}) \\
    GSM8K (10) & \PubFortyQEightGsmPpMean$\pm$\PubFortyQEightGsmPpSd & \PubFortyQEightGsmTpMean$\pm$\PubFortyQEightGsmTpSd & \PubFortyQEightGsmKFourMean$\pm$\PubFortyQEightGsmKFourSd & \textbf{\PubFortyQEightGsmKFiveMean$\pm$\PubFortyQEightGsmKFiveSd} & \textbf{\PubFortyQEightGsmKFiveSpeedPp$\times$} & \PubFortyMoeGsmPpMean$\pm$\PubFortyMoeGsmPpSd & \PubFortyMoeGsmKThreeMean$\pm$\PubFortyMoeGsmKThreeSd\ (\PubFortyMoeGsmKThreeAcceptMean\%) & \PubFortyMoeGsmAdapMean$\pm$\PubFortyMoeGsmAdapSd\ (\PubFortyMoeGsmAdapAcceptMean\%; \PubFortyMoeGsmAdapSpeedPp$\times$) \\
    MT-Bench (10) & \PubFortyQEightMtPpMean$\pm$\PubFortyQEightMtPpSd & \PubFortyQEightMtTpMean$\pm$\PubFortyQEightMtTpSd & \PubFortyQEightMtKFourMean$\pm$\PubFortyQEightMtKFourSd & \PubFortyQEightMtKFiveMean$\pm$\PubFortyQEightMtKFiveSd & \PubFortyQEightMtKFiveSpeedPp$\times$ & \PubFortyMoeMtPpMean$\pm$\PubFortyMoeMtPpSd & \PubFortyMoeMtKThreeMean$\pm$\PubFortyMoeMtKThreeSd\ (\PubFortyMoeMtKThreeAcceptMean\%) & \PubFortyMoeMtAdapMean$\pm$\PubFortyMoeMtAdapSd\ (\PubFortyMoeMtAdapAcceptMean\%; \PubFortyMoeMtAdapSpeedPp$\times$) \\
    CNN/DM (10) & \PubFortyQEightCnnPpMean$\pm$\PubFortyQEightCnnPpSd & \PubFortyQEightCnnTpMean$\pm$\PubFortyQEightCnnTpSd & \PubFortyQEightCnnKFourMean$\pm$\PubFortyQEightCnnKFourSd & \PubFortyQEightCnnKFiveMean$\pm$\PubFortyQEightCnnKFiveSd & \PubFortyQEightCnnKFiveSpeedPp$\times$ & \PubFortyMoeCnnPpMean$\pm$\PubFortyMoeCnnPpSd & \PubFortyMoeCnnKThreeMean$\pm$\PubFortyMoeCnnKThreeSd\ (\PubFortyMoeCnnKThreeAcceptMean\%) & \PubFortyMoeCnnAdapMean$\pm$\PubFortyMoeCnnAdapSd\ (\PubFortyMoeCnnAdapAcceptMean\%; \PubFortyMoeCnnAdapSpeedPp$\times$) \\
    \midrule
    \textbf{All \PubFortyTotalPrompts\ Mean} & \PubFortyQEightAllPpMean$\pm$\PubFortyQEightAllPpSd & \PubFortyQEightAllTpMean$\pm$\PubFortyQEightAllTpSd & \PubFortyQEightAllKFourMean$\pm$\PubFortyQEightAllKFourSd & \textbf{\PubFortyQEightAllKFiveMean$\pm$\PubFortyQEightAllKFiveSd} & \textbf{\PubFortyQEightAllKFiveSpeedPp$\times$} & \PubFortyMoeAllPpMean$\pm$\PubFortyMoeAllPpSd & \PubFortyMoeAllKThreeMean$\pm$\PubFortyMoeAllKThreeSd\ (\PubFortyMoeAllKThreeAcceptMean\%) & \textbf{\PubFortyMoeAllAdapMean$\pm$\PubFortyMoeAllAdapSd}\ (\PubFortyMoeAllAdapAcceptMean\%; \textbf{\PubFortyMoeAllAdapSpeedPp$\times$}) \\
    \bottomrule
  \end{tabular}
\end{table*}

\paragraph{Cross-Domain Scaling Across 40 Public Prompts (\texttt{Pub40-128})}
Figure~\ref{fig:gen_pareto}a and Table~\ref{tab:public40} report decode throughput across all \PubFortyTotalPrompts\ prompts of \texttt{Pub40-128}.
For dense \texttt{q8}, non-speculative $\text{TP}=2\times\text{PP}=3$ delivers a consistent \PubFortyQEightAllTpSpeedPp$\times$ speedup across all four datasets (\PubFortyQEightAllTpMean$\pm$\PubFortyQEightAllTpSd\ vs.\ \PubFortyQEightAllPpMean$\pm$\PubFortyQEightAllPpSd\,tok/s for \texttt{PP=7}, content-invariant CV~\PubFortyQEightPpCvPct\%).
Layering 1-hop \texttt{1+TP} speculative verification lifts pooled \texttt{q8} throughput to \textbf{\PubFortyQEightAllKFourMean$\pm$\PubFortyQEightAllKFourSd\,tok/s} at $K{=}4$ (\PubFortyQEightAllKFourSpeedPp$\times$ over \texttt{PP=7}, \PubFortyQEightAllKFourSpeedTgt$\times$ over \texttt{TP}, \PubFortyQEightAllKFourAcceptMean\% accept) and \textbf{\PubFortyQEightAllKFiveMean$\pm$\PubFortyQEightAllKFiveSd\,tok/s} at $K{=}5$ (\PubFortyQEightAllKFiveSpeedPp$\times$ over \texttt{PP=7}, \textbf{\PubFortyQEightAllKFiveSpeedTgt$\times$ pure speculative speedup over \texttt{TP}} on 100\% identical sequences, \PubFortyQEightAllKFiveAcceptMean\% accept), peaking at \PubFortyQEightGsmKFiveMean$\pm$\PubFortyQEightGsmKFiveSd\,tok/s (\PubFortyQEightGsmKFiveSpeedPp$\times$ vs.\ PP / \PubFortyQEightGsmKFiveSpeedTgt$\times$ vs.\ TP) on GSM8K and \PubFortyQEightHeKFiveMean$\pm$\PubFortyQEightHeKFiveSd\,tok/s (\PubFortyQEightHeKFiveSpeedPp$\times$) on HumanEval, while sustaining \PubFortyQEightCnnKFourMean$\pm$\PubFortyQEightCnnKFourSd\,tok/s (\PubFortyQEightCnnKFourSpeedPp$\times$) on low-predictability CNN/DailyMail summarization.

For sparse \texttt{35B-A3B}, measuring a dedicated \emph{unprofiled} \texttt{PP=7} baseline across all 40 prompts yields a rock-solid \PubFortyMoeAllPpMean$\pm$\PubFortyMoeAllPpSd\,tok/s (confirming that online router-index instrumentation drops throughput by \PubFortyMoeProfLossPct\%, inflating decode time by +\PubFortyMoeProfDecTimePct\% and TTFT by +\PubFortyMoeProfTtftPct\% while preserving 40/40$\times$128/128 identical outputs).
Against this clean unprofiled \texttt{PP=7} baseline, \texttt{1+6} speculative decode averages \textbf{\PubFortyMoeAllKThreeMean$\pm$\PubFortyMoeAllKThreeSd\,tok/s} ($K{=}3$, \textbf{\PubFortyMoeAllKThreeSpeedPp$\times$}, \PubFortyMoeAllKThreeAcceptMean\% accept) and \textbf{\PubFortyMoeAllAdapMean$\pm$\PubFortyMoeAllAdapSd\,tok/s} (Adaptive-$K$, \textbf{\PubFortyMoeAllAdapSpeedPp$\times$}, \PubFortyMoeAllAdapAcceptMean\% accept), peaking at \textbf{\PubFortyMoeHeAdapMean$\pm$\PubFortyMoeHeAdapSd\,tok/s} (\textbf{\PubFortyMoeHeAdapSpeedPp$\times$}, \PubFortyMoeHeAdapAcceptMean\% accept) on HumanEval and \PubFortyMoeGsmAdapMean$\pm$\PubFortyMoeGsmAdapSd\,tok/s (\PubFortyMoeGsmAdapSpeedPp$\times$) on GSM8K, while still beating unprofiled \texttt{PP=7} on CNN/DailyMail (\PubFortyMoeCnnAdapMean\,tok/s, \PubFortyMoeCnnAdapSpeedPp$\times$).

\paragraph{Runtime vs.\ Prompt-Content Variance Decomposition}
Because speculative decode throughput varies widely with prompt predictability (SD \PubFortyQEightAllKFiveSd--\PubFortyMoeAllAdapSd\,tok/s across 40 prompts), we repeated 8 stratified prompts (2 per dataset) across 3 independent trials for all four speculative modes (\VarDecompRepeatRuns\ repeat runs, \VarDecompRepeatExact/\VarDecompRepeatRuns\ exact 128/128 parity).
Within-prompt runtime noise is negligible: mean within-prompt CV on decode duration is only \textbf{\VarDecompQEightKFourDecCvPct\%} (\texttt{q8} $K{=}4$), \textbf{\VarDecompQEightKFiveDecCvPct\%} (\texttt{q8} $K{=}5$), \textbf{\VarDecompMoeKThreeDecCvPct\%} (\texttt{35B} $K{=}3$), and \textbf{\VarDecompMoeAdapDecCvPct\%} (\texttt{35B} Adaptive-$K$)---or \VarDecompQEightKFourReqCvPct\%--\VarDecompQEightKFiveReqCvPct\% on total request-to-last-token time---compared against adjusted across-prompt content SDs of \VarDecompMoeKThreeDecPromptSdS--\VarDecompQEightKFiveDecPromptSdS\,s on decode time (\VarDecompMoeKThreeReqPromptSdS--\VarDecompQEightKFiveReqPromptSdS\,s total).
Thus, $>99\%$ of dispersion in Table~\ref{tab:public40} arises from genuine workload predictability rather than cluster jitter.

\paragraph{Cross-Topology Logit Margins and Functional Task Parity}
Across all \CtqTotalPrompts\ \texttt{Pub40-128} prompts, \texttt{q8} \texttt{PP=7} and \texttt{TP=2$\times$PP=3} match identically on \CtqExactPrompts/\CtqTotalPrompts\ prompts (\CtqExactPos/\CtqTotalPos\ positions).
Capturing top-2 FP32 logits at every step (verified non-perturbing across \LogitProbeExact/\LogitProbePairs\ paired toggle checks) confirms that all \CtqDivergedPrompts\ first-divergence positions occur on near-tied logits: top-1 minus top-2 margins have median \CtqPpMarginMed\ (IQR \CtqPpMarginIqr, max \CtqPpMarginMax) under \texttt{PP=7} and median \CtqTpMarginMed\ (IQR \CtqTpMarginIqr, max \CtqTpMarginMax) under \texttt{TP$\times$PP}.
More importantly, executing all 10 HumanEval completions inside a restricted macOS \texttt{sandbox-exec} harness yields \textbf{identical functional task quality on both topologies}: \textbf{\CtqHePassPp/10 pass}, \CtqHeFailFunc/10 functional failure, and \CtqHeFailSyn/10 syntax error under both \texttt{PP=7} and \texttt{TP$\times$PP}, with \textbf{\CtqHeAgree/10 (100\%) exact per-problem outcome agreement} even across the three HumanEval prompts (\CtqHeExactTok/10 bitwise exact) where BF16 rounding shifted a late token.
On GSM8K, both topologies score \CtqGsmPassPp/10 identically because all \CtqGsmCapNoEos/10 chain-of-thought completions hit the fixed 128-token budget without emitting EOS (\CtqGsmUnresolved/10 truncated before a final numeric answer); evaluating multi-hundred-token reasoning accuracy therefore requires longer generation caps.

\paragraph{Multi-Trial Long-Context Prefill Scaling (2K--16K)}
To quantify whether pure \texttt{PP=7} prefill saturates switched GigE with rigorous statistical bounds, we ran \LcEightyTotalRuns\ alternating GigE/TB4 trials from 2,048 to \LcMaxTokens\ prompt tokens across microbatch sizes 32 and 128 ($n{=}3$ pairs/config for \texttt{q8}; $n{=}5$ pairs/config for unprofiled \texttt{35B-A3B}; \LcEightyExactRuns/\LcEightyTotalRuns\ admitted with zero OOMs and exact 16/16 token parity).
Enlarging the prefill microbatch from 32 to 128 substantially lifts GPU utilization on sparse \texttt{35B-A3B} at \LcMaxTokens\ tokens, cutting mean TTFT by \LcEightyMoeSixteenKMbDropPct\% from \LcEightyMoeSixteenKMbThirtyTwoTbS\,s to \LcEightyMoeSixteenKMbOneTwentyEightTbS\,s on TB4 (\LcEightyMoeSixteenKMbOneTwentyEightTbPreTps\,tok/s) and from \LcEightyMoeSixteenKMbThirtyTwoGigES\,s to \LcEightyMoeSixteenKMbOneTwentyEightGigES\,s on GigE (\LcEightyMoeSixteenKMbOneTwentyEightGigEPreTps\,tok/s).
Across every tested context length and microbatch, paired Fieller 95\% confidence intervals on the TB4/GigE TTFT ratio tightly bracket unity: at 16K/mb32, \LcEightyQEightSixteenKMbThirtyTwoRatio\ [\LcEightyQEightSixteenKMbThirtyTwoCiLo, \LcEightyQEightSixteenKMbThirtyTwoCiHi] on \texttt{q8} (\LcEightyQEightSixteenKMbThirtyTwoTbS\,s vs.\ \LcEightyQEightSixteenKMbThirtyTwoGigES\,s) and \LcEightyMoeSixteenKMbThirtyTwoRatio\ [\LcEightyMoeSixteenKMbThirtyTwoCiLo, \LcEightyMoeSixteenKMbThirtyTwoCiHi] on \texttt{35B-A3B}; at 16K/mb128, \LcEightyQEightSixteenKMbOneTwentyEightRatio\ [\LcEightyQEightSixteenKMbOneTwentyEightCiLo, \LcEightyQEightSixteenKMbOneTwentyEightCiHi] on \texttt{q8} (\LcEightyQEightSixteenKMbOneTwentyEightTbS\,s vs.\ \LcEightyQEightSixteenKMbOneTwentyEightGigES\,s) and \LcEightyMoeSixteenKMbOneTwentyEightRatio\ [\LcEightyMoeSixteenKMbOneTwentyEightCiLo, \LcEightyMoeSixteenKMbOneTwentyEightCiHi] on \texttt{35B-A3B} (2K--8K ratios likewise stay within \LcEightyTwoToEightKRatioMin--\LcEightyTwoToEightKRatioMax).
Pure \texttt{PP=7} prefill thus remains strictly compute-bound through \LcMaxTokens\ tokens: harvesting \TbOneHopBwFourMGbps\,Gbps Thunderbolt~4 requires high-frequency intra-layer communication such as $\text{TP}=2$ AllReduces or concurrent multi-stream EP.

\paragraph{Draft-Size Admission Boundary}
A natural question is whether a larger draft model improves acceptance enough to beat our \SmallDraftCheckpointGiB\,GiB 0.8B draft (\texttt{small}).
On \texttt{mini01}, \texttt{small} consumes only \DraftSmallRssGiB\,GiB peak RSS, drafts at \DraftSmallMsMin--\DraftSmallMsMax\,ms/token, and sustains \DraftSmallAcceptPct\% acceptance (\DraftSmallEmitPerRound\ emitted tokens/round, \DraftSmallTpsMin--\DraftSmallTpsMax\,tok/s end-to-end on \texttt{q8} \texttt{1+TP} \texttt{orig-64}).
By contrast, attempting to admit a 9B 8-bit draft (\texttt{xmid}, \DraftXmidWeightGiB\,GiB weights) requires \DraftXmidReqKThreeGiB\,GiB ($K{=}3$) to \DraftXmidReqKFourGiB\,GiB ($K{=}4$) once KV cache, scratch, and safety headroom are included---exceeding \texttt{mini01}'s \DraftXmidSafeBudgetGiB\,GiB live safe UMA budget (and additionally failing tokenizer chat-template parity despite identical \texttt{vocab.json}).
Specifically, although \texttt{mini01} configures a \WiredLimitMiB\,MiB (\DraftXmidWiredLimitGiB\,GiB) wired GPU ceiling, macOS kernel and resident host services leave \DraftXmidMiniOneAvailGiB\,GiB of live available RAM on the \NodeRamGiB\,GiB coordinator; \texttt{MemoryGovernor} enforces its \DraftXmidSafeRatioPct\% admission cap on $\min(M_{\text{wired}}, M_{\text{avail}})$ to preserve OS headroom ($\DraftXmidSafeRatioPct\%\times\DraftXmidMiniOneAvailGiB=\DraftXmidSafeBudgetGiB$\,GiB) and deterministically rejects \texttt{xmid} prior to weight loading with zero swap thrash, bounding the practical single-node draft envelope on \NodeRamGiB\,GiB M4 hosts to $\le$4B quantized models.

\subsection{Dual-Fabric MoE Routing and GPU-Only Energy--Latency Trade-Off}
\label{sec:eval_pareto}

\paragraph{Dual-Fabric MoE Expert Parallelism}
Table~\ref{tab:dual_fabric_ep} evaluates \sys's dual-fabric routing on \texttt{35B-A3B} \texttt{EP=7} (\texttt{orig-64}), confirming Design Implications~1 and~3.
For single-stream prefill, pure TB4 suffers from 2- and 3-hop L3 software forwarding (\MoeEpTbOnePreTps\,tok/s), falling behind GigE (\MoeEpUniformPrefillTps\,tok/s).
Routing 1-hop neighbors over TB4 and non-adjacent peers over switched GigE (Dual-Fabric) wins single-stream prefill at \MoeEpHybOnePreTps\,tok/s (\MoeEpHybShadowOnePreTps\,tok/s with hot shadows).
Under 7-stream concurrent prefill, however, the switched GigE plane saturates at \MoeEpGigESevenPreTps\,tok/s aggregate, whereas pure TB4 exploits its higher aggregate ring bisection bandwidth to scale \textbf{\MoeEpTbSevenVsGigERatio$\times$} to \MoeEpTbSevenPreTps\,tok/s.
Pairing dual-fabric routing with prefill-profiled hot shadows lifts 7-stream prefill by \MoeEpHybShadowPreRatio$\times$ (\MoeEpHybSevenPreTps\ to \MoeEpHybShadowSevenPreTps\,tok/s), yet leaves 7-stream decode degraded (\MoeEpHybShadowDecRatio$\times$, \MoeEpHybShadowSevenDecTps\ vs.\ \MoeEpHybSevenDecTps\,tok/s) due to Wall~3's phase shift.

\begin{table}[t]
  \centering
  \caption{Sparse 35B-A3B \texttt{EP=7} throughput (tok/s, \texttt{orig-64}) across single-stream (1s) and 7-stream (7s) concurrent workloads on GigE, pure TB4 $C_7$, and Dual-Fabric (1-hop TB4 + multi-hop GigE).}
  \label{tab:dual_fabric_ep}
  \footnotesize
  \setlength{\tabcolsep}{3.0pt}
  \begin{tabular}{@{}lrrrr@{}}
    \toprule
    \textbf{EP=7 Placement \& Fabric} & \textbf{1s Pre} & \textbf{1s Dec} & \textbf{7s Pre} & \textbf{7s Dec} \\
    \midrule
    Uniform $\cdot$ GigE & \MoeEpUniformPrefillTps & \MoeEpUniformTps & \MoeEpGigESevenPreTps & \MoeEpGigESevenDecTps \\
    Hot Shadows $\cdot$ GigE & \MoeEpShadowPrefillTps & \MoeEpShadowTps & \MoeEpGigEShadowSevenPreTps & \MoeEpGigEShadowSevenDecTps \\
    Uniform $\cdot$ Pure TB4 $C_7$ & \MoeEpTbOnePreTps & \MoeEpTbOneDecTps & \textbf{\MoeEpTbSevenPreTps} & \MoeEpTbSevenDecTps \\
    Uniform $\cdot$ Dual-Fabric & \MoeEpHybOnePreTps & \MoeEpHybOneDecTps & \MoeEpHybSevenPreTps & \MoeEpHybSevenDecTps \\
    Hot Shadows $\cdot$ Dual-Fabric & \textbf{\MoeEpHybShadowOnePreTps} & \textbf{\MoeEpHybShadowOneDecTps} & \MoeEpHybShadowSevenPreTps & \MoeEpHybShadowSevenDecTps \\
    \bottomrule
  \end{tabular}
\end{table}

\paragraph{GPU-Only Energy--Latency Trade-Off}
Figure~\ref{fig:gen_pareto}b plots synchronized 7-node \texttt{macmon} GPU-only power (W) against decode throughput (tok/s) across \texttt{off}, \texttt{all}, and \texttt{decode\_only} keep-warm policies on \texttt{q8} \texttt{orig-64} (10 warmed trials/policy for \texttt{off} and \texttt{decode\_only}; 2 trials for \texttt{all}; wall-plug and separate DRAM rail power are unmeasured).
Keep-warm is a \emph{latency-oriented scheduling policy for interactive decode}, not an unconditional energy optimization: disabling keep-warm (\texttt{off}) minimizes GPU-reported energy (\HtenQEightKFourOffJTok--\HtenQEightTpOffJTok\,J/tok at \HtenQEightTpOffClusterW--\HtenQEightKFourOffClusterW\,W cluster GPU power) at the cost of DVFS-collapsed throughput---\HtenQEightTpOffTps$\pm$\HtenQEightTpOffTpsSd\,tok/s for non-speculative \texttt{TP=2$\times$PP=3} and bimodal \HtenQEightKFourOffTps$\pm$\HtenQEightKFourOffTpsSd\,tok/s for speculative \texttt{1+TP} $K{=}4$.
Enabling \texttt{decode\_only} keep-warm lifts non-speculative \texttt{TP} by \HtenQEightTpKwRescue$\times$ (\HtenQEightTpDecTps\ vs.\ \HtenQEightTpOffTps\,tok/s at \HtenQEightTpDecClusterW\,W and \HtenQEightTpDecJTok\,J/tok) and lifts speculative \texttt{1+TP} $K{=}4$ by \HtenQEightKFourKwRescue$\times$ (\HtenQEightKFourDecTps\ vs.\ \HtenQEightKFourOffTps\,tok/s at \HtenQEightKFourDecClusterW\,W, \HtenQEightKFourDecNodeW\,W/node, and \HtenQEightKFourDecJTok\,J/tok; $K{=}5$: \HtenQEightKFiveDecTps\,tok/s at \HtenQEightKFiveDecClusterW\,W and \HtenQEightKFiveDecJTok\,J/tok).
Crucially, under the same \texttt{decode\_only} keep-warm policy, combining speculative verification with keep-warm is strictly Pareto-superior to non-speculative TP: because $K{=}4$ amortizes each warm-waiting round across multiple accepted tokens, it achieves \textbf{\HtenQEightSpecEnergySavingsPct\% lower GPU-reported decode energy per token} than non-speculative \texttt{TP} (\HtenQEightKFourDecJTok\ vs.\ \HtenQEightTpDecJTok\,J/tok) while more than doubling decode speed (\HtenQEightKFourDecTps\ vs.\ \HtenQEightTpDecTps\,tok/s).
Finally, we report one candid negative finding: although \texttt{decode\_only} reliably defers the first keep-warm kernel until \EnDecOnlyFirstWarmMinMs--\EnDecOnlyFirstWarmMaxMs\,ms after the first token (eliminating prefill contention across aligned traces), it did not consistently reduce TTFT relative to \texttt{all} (\HtenQEightKFourDecTtft\,ms vs.\ \EnKFourAllTtftMs\,ms for $K{=}4$; \HtenQEightKFourOffTtft\,ms for \texttt{off}), indicating that prefill TTFT under $\text{TP}=2\times\text{PP}=3$ is dominated by chunk synchronization and cold-stage dispatch rather than keep-warm interference.

\section{Discussion: Design Rules and Limitations}
\label{sec:discussion}

Although \sys is measured exclusively on Apple M4 Mac minis running macOS~\OsVersion, the three hardware walls it exposes motivate broader engineering hypotheses for emerging unified-memory desktop and edge AI clusters connected via consumer point-to-point interconnects (\eg other Apple Silicon M-series workstations, and potentially AMD Strix Halo mini-PCs or NVIDIA DGX Spark nodes, whose exact forwarding and DVFS behaviors require independent characterization).
We distill five transferable design guidelines and testable hypotheses from our M4 findings, and then examine \sys's current limitations.

\subsection{Five Systems Design Guidelines for Commodity UMA Clusters}
\label{sec:design_rules}

\begin{enumerate}
  \item \textbf{Never Trust OS L3 Forwarding on Point-to-Point Consumer Fabrics.}
  Point-to-point Thunderbolt/USB4 and consumer RDMA-less rings exhibit sharp performance cliffs once software IP forwarding enters the path (\TbCliffTwoHopRatio$\times$--\TbCliffThreeHopRatio$\times$ degradation on macOS, falling below switched GigE).
  Runtimes should map latency-critical pipeline and tensor-parallel datapaths strictly onto 1-hop physical edges (such as our $C_7$ 1-hop chain relay) and offload non-adjacent all-to-all traffic onto a secondary switched plane.

  \item \textbf{Treat Pipeline Bubbles as Millisecond-Scale DVFS Hazards.}
  Consumer UMA SoCs optimize aggressively for acoustic and battery efficiency, dropping GPU frequencies within \DvfsOnsetTFiveMs--\DvfsOnsetTOneMs\,ms of idleness.
  System builders must profile \emph{idle-gap latency sweeps}---not only steady-state peak throughput---because any serial pipeline whose inter-stage wait exceeds the SoC's DVFS onset threshold risks a positive-feedback slowdown spiral.

  \item \textbf{Co-Design Speculative Verification with Hybrid-Attention State Geometry.}
  As frontier open-weight models increasingly adopt hybrid linear/full-attention backbones (Gated DeltaNet, Mamba), KV-pointer trimming alone no longer suffices for speculative rollback.
  Capturing per-step recurrent snapshots during a single $(K{+}1)$-row forward pass trades modest, bounded UMA capacity ($\sim$3.06\,MiB/layer/step, \ie $\sim$588\,MiB incremental overhead for $K{=}4$ on 27B \texttt{q8}) for zero-weight-read $O(1)$ rollback (\OptOneCommitMinMs--\OptOneCommitMaxMs\,ms/round), making speculative decoding decisively profitable even over commodity interconnects.

  \item \textbf{Match MoE Parallelism to Wire-to-Compute Ratio and Routing Phase Shifts.}
  On 1--11\,Gbps links, single-stream MoE Expert Parallelism pays a \MoeWireRatioEpOverPp$\times$ wire-traffic penalty over contiguous Pipeline Parallelism, while prefill-to-decode routing phase shifts (\PubFortyMoePerPromptDecOnPrefMean\%$\pm$\PubFortyMoePerPromptDecOnPrefSd\% per prompt and \PubFortyMoePoolDecOnPref\% pooled across \PubFortyTotalPrompts\ public prompts) undermine static prefill-profiled shadow replicas during decode.
  Interactive low-concurrency MoE serving should default to PP plus speculative verification, reserving EP (and hot shadows) for multi-stream prefill where aggregate bisection bandwidth and batching amortize all-to-all coordination.

  \item \textbf{Enforce Streaming Offline Sharding and Live Admission Control.}
  Commodity edge nodes frequently exhibit heterogeneous free disk space and shared OS memory pressure.
  Deploying multi-shard checkpoints via whole-file downloads invites disk OOM failures (as observed with stock \texttt{mlx\_lm} on \texttt{mini06}) and heavy host swapping (\StockFiveQEightTbSwapMiB\,MiB).
  Streaming offline stage slicers paired with live OS-aware admission governors keep swap flat (\MinimeshPeakSwapMiB\,MiB) and provide conservative admission control that empirically prevents OOM and swap thrashing across all evaluated configurations.
\end{enumerate}

\subsection{Limitations and Future Work}
\label{sec:limitations}

\paragraph{Energy Cost of Software Keep-Warm and Prefill TTFT}
Software keep-warm is a latency-oriented scheduling policy for interactive decode that explicitly trades electrical power for responsiveness: across 10 trials on \texttt{q8} \texttt{orig-64}, decode-only keep-warm increases 7-node GPU-only power from \HtenQEightKFourOffClusterW\,W to \HtenQEightKFourDecClusterW\,W (\HtenQEightKFourDecNodeW\,W/node) and GPU-reported energy from \HtenQEightKFourOffJTok\ to \HtenQEightKFourDecJTok\,J/tok to gain \HtenQEightKFourKwRescue$\times$ faster decode on \texttt{1+TP} $K{=}4$ while collapsing run-to-run SD \HtenQEightKFourSdCollapse$\times$ (with speculative decoding lowering GPU-reported decode energy by \HtenQEightSpecEnergySavingsPct\% relative to non-speculative TP under the same keep-warm policy at \HtenQEightTpDecJTok\,J/tok).
Moreover, our \texttt{macmon} telemetry measures device GPU power only; wall-plug and separate DRAM rail power remain unmeasured.
Equally important, deferring keep-warm until decode (\texttt{decode\_only}) did not consistently lower TTFT relative to \texttt{all} (\HtenQEightKFourDecTtft\ vs.\ \EnKFourAllTtftMs\,ms), showing that prefill cold-start latency requires dedicated scheduling optimizations---or ideally, an OS-level performance-state hint API that holds memory/GPU clocks across sub-second RPC waits without burning compute on dummy matmuls.

\paragraph{Online Decode-Phase MoE Shadow Adaptation}
Our MoE shadow experiments used static prefill-profiled replicas, exposing why prefill hot sets miss \PubFortyMoePoolDecOnPref\%--bounded decode dispatches across diverse prompts.
An intriguing direction for future work is \emph{online decode-phase shadow migration}: dynamically swapping a small sliding window of decode-hot experts into spare UMA headroom as generation unfolds, or decoupling prefill (EP over TB4) from decode (PP+speculation) in a disaggregated edge serving architecture.

\paragraph{Cross-Topology Numerical Divergence, Generation Caps, and Concurrency Scope}
While \sys achieves 100\% bitwise-exact 128/128 token parity between speculative and non-speculative execution within each topology (\MpSpecTargetExactRuns/\MpSpecTotalRuns\ controlled runs, \PubFortyTotalPrompts/\PubFortyTotalPrompts\ public prompts across all four speculative modes, and \VarDecompRepeatExact/\VarDecompRepeatRuns\ repeat trials), row-parallel BF16 partial-sum rounding can still shift greedy argmax choices relative to unsharded PP at tight logit ties (\CtqExactPrompts/\CtqTotalPrompts\ exact public prompts; median first-divergence margins \CtqPpMarginMed/\CtqTpMarginMed; Section~\ref{sec:eval_generalization}).
Sandboxed HumanEval unit tests confirm identical \CtqHePassPp/10 functional pass rates (\CtqHeAgree/10 agreement) across both topologies, whereas GSM8K evaluation under a fixed 128-token cap truncates \CtqGsmUnresolved/10 chain-of-thought solutions before final answer extraction; full FP32 AllReduce would eliminate BF16 tie-breaking shifts at $2\times$ wire bandwidth cost, and longer token budgets are needed for end-to-end math accuracy studies.
Finally, our study focuses on single-request interactive latency and 7-stream concurrent EP; extending \sys to continuous multi-user batching (where natural request overlap shrinks pipeline bubbles and reduces reliance on keep-warm) and additional model families remains future work.

\section{Related Work}
\label{sec:related}

\begin{table*}[t]
  \centering
  \caption{Qualitative positioning of \sys against datacenter, commodity Apple Silicon, speculative-decoding, and sparse MoE inference systems across five design axes.}
  \label{tab:related_work}
  \scriptsize
  \setlength{\tabcolsep}{2.6pt}
  \begin{tabular}{@{}llllll@{}}
    \toprule
    \textbf{System} & \textbf{Interconnect} & \textbf{Hybrid-Attn Rollback} & \textbf{UMA Mem / Disk Adm.} & \textbf{DVFS Mitigation} & \textbf{MoE Routing Shift} \\
    \midrule
    MLX / \texttt{JACCL}~\cite{hannun2023mlx} & TCP ring / TB5 RDMA & Standard KV only & Whole-shard \texttt{mlx\_lm} & None (OS gov.) & No \\
    \texttt{llama.cpp} RPC~\cite{gerganov2023llamacpp} & Generic TCP/IP RPC & Standard KV / replay & Manual layer split & None & No \\
    EXO~\cite{exo2024} & P2P LAN / TB4 ring & Standard KV only & Dynamic RAM split & None & No \\
    Petals~\cite{borzunov2023petals} & Geo-distributed WAN & Standard KV only & Per-block hosting & None & No \\
    Medusa / EAGLE~\cite{cai2024medusa,li2024eagle} & Single-node / NVLink & KV-pointer tree trim & N/A (datacenter VRAM) & None & No \\
    DeepSpeed-MoE / DeepEP~\cite{rajbhandari2022deepspeed,deepseek2024v3} & High-BW IB / NVLink & N/A & Datacenter HBM & None (server) & Dynamic / static \\
    \midrule
    \textbf{\sys (This Work)} & \textbf{1-hop TB4 + GigE} & \textbf{In-pass SSR ($O(1)$, 0 wt)} & \textbf{Offline 3D + live gov.} & \textbf{Decode keep-warm} & \textbf{PP+SSR / EP pre} \\
    \bottomrule
  \end{tabular}
\end{table*}

Table~\ref{tab:related_work} positions \sys relative to datacenter, commodity desktop, speculative-decoding, and sparse MoE inference systems.

\paragraph{Distributed LLM Inference on Datacenter and Apple Silicon Clusters}
Foundational model-parallel serving systems---including Megatron-LM~\cite{shoeybi2019megatron}, GPipe~\cite{huang2019gpipe}, PipeDream~\cite{narayanan2019pipedream}, Alpa~\cite{zheng2022alpa}, vLLM~\cite{kwon2023vllm}, and DistServe~\cite{zhong2024distserve}---assume datacenter-class NVLink/InfiniBand fabrics with uniform bisection bandwidth, dedicated HBM, and sustained server GPU power envelopes.
On commodity hardware and Apple Silicon, MLX~\cite{hannun2023mlx} (evaluated here at v\MlxVersion\ with \texttt{mlx\_lm}~v\MlxLmVersion) provides unified-memory execution and distributed backends including TCP ring and Thunderbolt~5 RDMA (\texttt{JACCL}), while community engines such as Petals~\cite{borzunov2023petals}, \texttt{llama.cpp} RPC~\cite{gerganov2023llamacpp}, EXO~\cite{exo2024}, and local Apple Silicon servers such as \texttt{vllm-mlx} target decentralized or desktop serving.
Crucially, hardware RDMA via \texttt{JACCL} requires Thunderbolt~5-capable high-end Macs (\eg Mac Studio M4/M5 Max/Ultra running macOS~26.2+ with \texttt{rdma\_ctl}), which is unavailable on base-model Thunderbolt~4 M4 Mac minis.
\sys specifically addresses commodity Apple Silicon clusters \emph{without} hardware TB5 RDMA, where macOS's multi-hop L3 IP-forwarding cliff, M4's \DvfsOnsetTFiveMs--\DvfsOnsetTOneMs\,ms two-stage GPU DVFS collapse, hybrid-attention speculative rollback, and disk-constrained 3D MoE slicing govern end-to-end performance---outperforming 5-trial stock \texttt{mlx.distributed} TB4 by \HtenQEightSpeedupStockTb$\times$ on matched \texttt{orig-64} dense 27B \texttt{q8} while remaining deployable where stock sharding hits disk OOM.

\paragraph{Speculative Decoding and Hybrid Linear-Attention Models}
Speculative decoding~\cite{leviathan2023speculative,chen2023accelerating} amortizes target-model weight reads across $K$ drafted tokens, with tree-structured and feature-level extensions such as Medusa~\cite{cai2024medusa} and EAGLE~\cite{li2024eagle} further raising acceptance rates across benchmarks~\cite{xia2024unlocking}.
Recent linear-attention and state-space models---including Mamba~\cite{gu2023mamba}, Gated DeltaNet~\cite{yang2024gated}, and the hybrid Qwen3.5/3.6 family~\cite{yang2025qwen3,qwen2026qwen35}---interleave or replace quadratic attention with recurrent states that cannot be rewound via KV-pointer arithmetic alone.
Without claiming that tree- or feature-based drafters cannot be adapted to recurrent layers, \sys's Single-Pass Snapshot Rollback (SSR) specifically solves \emph{in-pass recurrent and convolutional state rollback}: capturing lightweight per-step snapshots on the fly yields $O(1)$ zero-weight-read commit (\OptOneCommitMinMs--\OptOneCommitMaxMs\,ms/round) across distributed hybrid dense and MoE stages with exact within-topology parity.

\paragraph{Distributed MoE Serving and Static Expert Placement}
Datacenter MoE runtimes such as DeepSpeed-MoE~\cite{rajbhandari2022deepspeed}, Tutel~\cite{hwang2023tutel}, MegaBlocks~\cite{gale2023megablocks}, and DeepSeek-V3's DeepEP~\cite{deepseek2024v3} rely on high-speed all-to-all fabrics and dynamic load balancing to scale Expert Parallelism across hundreds of GPUs, while static hot-expert replication policies cache skewed experts based on offline or prompt-level counts.
\sys demonstrates that on commodity 1--11\,Gbps links, single-stream EP suffers a \MoeWireRatioEpOverPp$\times$ aggregate decode wire penalty over PP (\MoeEpPayloadPct\% pure tensor payload; \MoeEpDedupFloorRatio$\times$ floor even under ideal bidirectional per-peer deduplication), and quantifies a sharp prefill-to-decode routing phase shift (\PubFortyMoePerPromptDecOnPrefTwo\%$\pm$\PubFortyMoePerPromptDecOnPrefSdTwo\% per prompt and \PubFortyMoePoolDecOnPrefTwo\% pooled on \texttt{Pub40-128}) that causes static prefill-profiled shadow replicas to boost concurrent prefill (\MoeEpGigEShadowPreRatio$\times$) while degrading decode (\MoeEpGigEShadowDecRatio$\times$).

\paragraph{DVFS and Energy-Aware ML Serving}
Energy-aware serving frameworks---such as Zeus~\cite{you2023zeus}, Clover~\cite{li2023clover}, and DynamoLLM~\cite{stojkovic2025dynamollm}---proactively tune server GPU power caps and frequencies to save energy under SLO constraints, assuming GPUs otherwise sustain high operating frequencies.
Commodity Apple Silicon UMA clusters exhibit the opposite failure mode: aggressive hardware power governors downclock GPUs within milliseconds of pipeline idleness, triggering a \DvfsTFiveStageTwoRatio$\times$ latency collapse that silently breaks multi-node tensor/pipeline parallelism.
\sys's decode-only keep-warm frames this as an explicit latency-oriented scheduling policy for interactive decode and shows how speculative verification lowers GPU-reported decode energy by \HtenQEightSpecEnergySavingsPct\% relative to non-speculative TP under the same keep-warm policy.

\section{Conclusion}
\label{sec:conclusion}

Interactive serving of 27B--35B dense hybrid and sparse MoE language models on commodity Apple Silicon clusters is bottlenecked not merely by raw memory bandwidth, but by three interacting physical-system realities: macOS's \TbCliffThreeHopRatio$\times$ multi-hop Thunderbolt~4 forwarding cliff, Apple M4's millisecond-scale two-stage GPU DVFS collapse under pipeline bubbles, and the \MoeWireRatioEpOverPp$\times$ wire amplification and prefill-to-decode routing phase shift of sparse MoE layers.
\sys demonstrates that co-designing the inference runtime around these exact invariants unlocks interactive performance from off-the-shelf desktop hardware.

By mapping \emph{1~Draft + ($\text{TP}{=}2\times\text{PP}{=}3$)} strictly onto 1-hop $C_7$ TB4 cables, eliminating speculative replay and bonus forwards via Single-Pass Snapshot Rollback (SSR), and mitigating inter-stage DVFS collapse with request-scoped decode-only GPU keep-warm, \sys transforms a \HtenQEightTpOffTps\,tok/s DVFS-collapsed TP cluster into a \HtenQEightKFourDecTps$\pm$\HtenQEightKFourDecTpsSd\,tok/s (\texttt{orig-64}, 10 trials; \HtenQEightSpeedupStockTb$\times$ end-to-end over 5-trial matched stock \texttt{mlx.distributed} TB4) to \PubFortyQEightGsmKFiveMean\,tok/s (\texttt{Pub40-128} GSM8K) dense server and a \PubFortyMoeAllAdapMean--\PubFortyMoeHeAdapMean\,tok/s sparse MoE server (\PubFortyMoeAllAdapSpeedPp$\times$--\PubFortyMoeHeAdapSpeedPp$\times$ over unprofiled \texttt{PP=7}) where stock \texttt{mlx\_lm} fails disk admission.
Equally importantly, our \LcEightyTotalRuns-run long-context scaling sweep (\LcEightyExactRuns/\LcEightyTotalRuns\ verified up to \LcMaxTokens\ tokens with paired Fieller CIs), variance decomposition ($<1\%$ runtime CV), sandboxed HumanEval parity (\CtqHePassPp/10 matched), draft-size admission boundary, and 10-trial 7-node power telemetry clarify where commodity desktop clusters excel---single-user and small-team private interactive inference---and where datacenter interconnects and P-state controls remain irreplaceable.
We hope \sys's empirical methodology, five systems design rules, and \ManifestFilesVerified-file SHA-256-verified artifact archive provide a reproducible foundation for future distributed inference systems on unified-memory edge clusters.

\bibliographystyle{ACM-Reference-Format}
\bibliography{refs}

\end{document}